\documentclass[journal,10pt]{IEEEtran}
\usepackage{amsfonts}
\usepackage[cmex10]{amsmath}
\usepackage{amssymb}
\usepackage{amsthm}

\usepackage{graphicx}
\usepackage{algorithmicx}
\usepackage{algorithm}
\usepackage{epstopdf}
\usepackage{algpseudocode}
\usepackage{array}
\usepackage{eqparbox}
\usepackage{subfig}
\usepackage{textcomp}
\usepackage{stfloats}
\usepackage{url}
\usepackage{verbatim}
\usepackage{bm}
\usepackage{booktabs}
\usepackage{float}
\usepackage{flushend}
\usepackage{cleveref}

\newtheorem{lemma}{Lemma}
\theoremstyle{plain}
\newtheorem{proposition}{Proposition}
\crefname{figure}{Fig.}{Figs.}
\crefname{section}{Section}{Sections}
\usepackage{cite}
\usepackage[english]{babel}

\begin{document}

\title{Performance Analysis of Multi-RIS-assisted
Integrated Sensing and Communication Networks}

\author{Ran Tao\textsuperscript{1},Yue~Wu\textsuperscript{2}, %Wuling Liu\textsuperscript{3},
 Xiaoli Chu\textsuperscript{1},~\IEEEmembership{Senior~Member,~IEEE}, and  Jie Zhang\textsuperscript{3},~\IEEEmembership{Senior~Member,~IEEE}% <-this % stops a space

\thanks{This work was supported in part by the Horizon Europe Research and Innovation Program under Grant No. 101212141.}

}

\maketitle

\begin{abstract}
Integrated sensing and communication (ISAC) is emerging as a key sixth-generation (6G) enabling technology by tightly integrating wireless sensing and data transmission through shared spectrum, waveforms, and hardware. However, blockage-sensitive high-frequency links can severely degrade both coverage and sensing reliability. To address this challenge, distributed reconfigurable intelligent surfaces (RISs) can be deployed to create controllable line-of-sight (LoS) links between base stations (BSs) and user equipment (UEs). In this paper, we propose a multi-RIS cooperative transmission scheme for ISAC networks and analyze the sensing accuracy and communication coverage using stochastic-geometry tools.
To mitigate RIS-mediated sensing interference caused by non-target objects
and neighboring BSs, we propose an RIS-based sensing interference suppression (RIS-IS) scheme and derive the sensing Cramér--Rao lower bound (CRLB) for both direct-transmission (DT) and RIS-assisted UEs. We further incorporate sensing-induced positioning errors into the communication coverage analysis under a received-power-threshold-based LoS/NLoS-aware association policy, thereby explicitly characterizing the sensing--communication coupling in ISAC systems.
Numerical results validate the derived expressions and show how  the ISAC coverage is affected by BS
and RIS densities, RIS deployment radius, received-power threshold, and
sensing-interference suppression radius. In particular, the proposed RIS-IS
scheme improves the coverage probability by approximately $29\%$ at a
signal-to-interference-plus-noise ratio (SINR) threshold of $5$ dB, while the proposed multi-RIS cooperative transmission scheme achieves an
approximately $26\%$ coverage gain over the conventional nearest-RIS
association model at the same SINR threshold.


\end{abstract}

\section{Introduction}

Integrated sensing and communication (ISAC) is regarded as a key enabling technology for 6G networks, as it integrates wireless sensing and data transmission into a unified system by sharing spectrum, waveforms, and hardware platforms~\cite{9705498}. This co-design enables high-throughput communication and high-resolution sensing simultaneously, thereby supporting emerging location-aware applications such as smart cities, intelligent manufacturing, and autonomous driving through enhanced environmental perception and situational awareness~\cite{10680056}.

However, high-accuracy radar sensing often requires reliable line-of-sight (LoS) links between radar-enabled base stations (BSs) and targets. In practice, targets may lie in non-line-of-sight (NLoS) regions, leading to frequent blockages in both sensing and communication links~\cite{10579074,10858764}. Reconfigurable intelligent surfaces (RISs) provide a promising solution by reconfiguring the wireless propagation environment. Specifically, an RIS consists of a large number of passive programmable elements that adjust the phase and amplitude of incident signals, enabling virtual LoS links, enhancing received power, and extending network coverage~\cite{9424177,9779790}. Nevertheless, RISs may also introduce substantial reflected interference~\cite{9940989}. Moreover, sensing signals in ISAC systems are particularly vulnerable to interference, since the useful echo signals suffer from round-trip path loss~\cite{10735119}. Therefore, it remains unclear how much RISs can improve ISAC network coverage under stringent sensing-accuracy requirements, especially when sensing interference management is considered. To address this issue, we develop a stochastic-geometry framework for distributed RIS-assisted ISAC networks, which captures the large-scale spatial randomness inherent in such systems.

\subsection{Related Works}

The performance analysis of ISAC networks has attracted growing attention, but remains at an early stage. Existing works have derived communication and sensing coverage under blockage effects~\cite{10579074}, characterized sensing interference and joint coverage in vehicular networks~\cite{11098889}, and studied cooperative ISAC via coordinated beamforming or Coordinated Multi-Point (CoMP)-based joint transmission and distributed radar~\cite{10735119,10769538}. In addition, link-level and network-level interference challenges, as well as potential interference mitigation techniques, were investigated in \cite{10663787,10663785}, while resource-constrained sensing/communication coverage and their trade-offs were analyzed in \cite{10556618,10217179}.

RISs have been widely investigated for enhancing ISAC performance. For example, RIS-assisted beam training and target sensing were studied in \cite{10215321}, while joint optimization of transmit beamforming, RIS reflection, and radar receive filtering was considered in \cite{10054402}. RIS phase control for multi-user transmission and multi-target cooperative sensing was investigated in \cite{10411853}, and robust physical-layer security under sensing uncertainty was studied in \cite{10870062}.

Stochastic geometry has also been extensively used for large-scale RIS-assisted communication networks~\cite{9110835,9174910,9440664,10064007,10938034}. These works showed that RIS deployment can improve spectral/energy efficiency, mitigate coverage blind spots, and enable tractable coverage analysis through composite-channel approximations such as moment matching and Gamma modeling. More recently, \cite{10938034} analyzed the conditional coverage probability and ergodic rate of RIS-assisted ISAC networks.

\subsection{Contributions}
In this work, we analyze multi-RIS-assisted ISAC networks in terms of UE
positioning accuracy and communication coverage. We consider both
RIS-assisted UEs and direct-transmission (DT) UEs under a LoS/NLoS-aware
association policy, derive tractable positioning CRLB expressions, and
incorporate the resulting positioning uncertainty into the communication
coverage analysis. In addition, we propose an RIS-based sensing interference
suppression (RIS-IS) scheme to mitigate RIS-mediated sensing interference
caused by non-target objects and neighboring BSs.

The main contributions of this paper are summarized as:
\begin{itemize}
\item We propose a BS-centered multi-RIS cooperative transmission framework
for large-scale ISAC networks, where multiple RISs associated with each BS
jointly assist weak direct-link UEs. A received-power-threshold-based
LoS/NLoS-aware association policy is developed, and the corresponding
association probabilities and serving-distance distributions are derived.

\item We propose an RIS-IS
scheme to mitigate RIS-mediated sensing interference. By steering nulls
toward non-target objects and neighboring BSs, the proposed scheme reduces
the interference observed at sensing BSs while accounting for the associated
RIS target-gain loss.

\item We derive closed-form and tractable positioning CRLB expressions for
both RIS-assisted and DT UEs. The analysis characterizes the effects of BS
density, the number of RISs, RIS deployment radius, and BS--UE distance on positioning accuracy, and further provides
tractable lower bounds and asymptotic scaling laws.

\item We analytically characterize the sensing--communication coupling by
incorporating the interference-aware positioning CRLB into the communication
coverage analysis through positioning error induced beam misalignment. The
resulting coverage probability is derived using stochastic geometry and
validated by Monte Carlo (MC) simulations, which also demonstrate the coverage gains
of the proposed multi-RIS cooperative transmission and RIS-IS schemes over
the benchmark in~\cite{10938034}.
\end{itemize}

The rest of the  paper is organized as follows. Section~\ref{sec:system-model} describes  the system model. Section~\ref{sec:coverage probability sensing} derives the sensing performance of both LoS and NLoS UEs in terms of positioning coverage probability. Section~\ref{sec:communication performance} derives the communication coverage probability based on the sensing performance . Numerical and simulation results are shown in Section~\ref{sec:numerical results} and we conclude the paper in Section~\ref{sec:conclusion}.

\section{System Model}
\label{sec:system-model}
\begin{figure}[h]
    \centering
    \includegraphics[width=\linewidth]{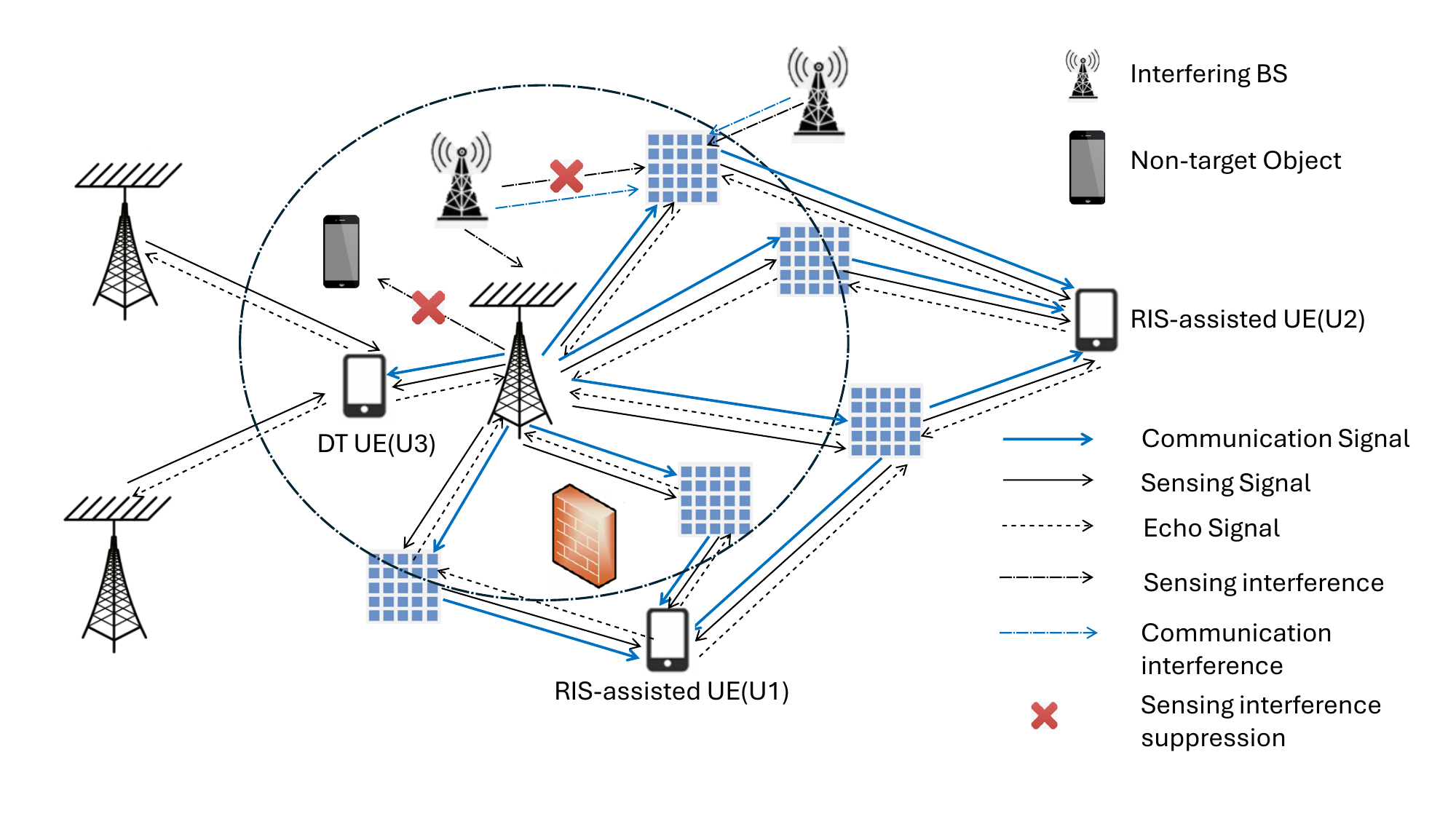}
    \caption{ System Model }
    \label{fig:overall}
\end{figure}

\subsection{Network Model}
\label{networkmodel}

We consider a multi-RIS-assisted ISAC network, where BSs provide both
positioning and communication services to UEs during downlink
transmission. The BS locations are modeled as a two-dimensional
homogeneous Poisson point process (HPPP) $\Phi_m$ with density
$\lambda_m$. Each BS is equipped with a ULA consisting of $M_t$ transmit
antennas and $M_r$ receive antennas, and performs monostatic sensing.
Communication and sensing signals are assumed to be transmitted over
orthogonal resources or effectively separated through waveform-domain
processing. Accordingly, each BS transmits with power $P_c$ for
communication and $P_s$ for sensing.  Non-coherent MIMO
radar is considered due to its practical implementation advantages.

For BS $x_{m_i}\in\Phi_m$, $K$ assisting RISs, each with $N$
reflecting elements, are independently and uniformly distributed in the
annulus centered at $x_{m_i}$ with inner radius $\rho_0$ and outer
radius $R$. No RIS is shared by more than one BS, and the annular regions associated with any two BSs do not overlap. The locations of UEs are modeled as an independent HPPP with density
$\lambda_u$. The locations of Blockages are modeled by another independent HPPP $\Phi_{Lw}$ with density
$\lambda_L$. Following \cite{6840343}, the LoS probability of a link with
distance $r$ is given by:
\begin{equation}
P_{\mathrm{LoS}}(r)=\exp(-\beta r),
\end{equation}
where $\beta=2\lambda_L\mathbb E[L]/\pi$ is the blockage parameter. Here blockages are modeled as randomly oriented line segments on the two-dimensional
horizontal plane, $\lambda_L$ denotes the density of blockage centers, and
$\mathbb E[L]$ is the average length of the blockage segments.

Based on the above blockage model, UEs are classified into three disjoint
sets according to the LoS/NLoS state and the average received power  from the nearest BS.
Specifically,
\begin{equation}
\label{transmission set}
u\in
\begin{cases}
\mathcal U_1, & \mathrm{NLoS},\\
\mathcal U_2, & \mathrm{LoS}\ \mathrm{and}\ P_cM_t r_m^{-\alpha_L}<P_T,\\
\mathcal U_3, & \mathrm{LoS}\ \mathrm{and}\ P_cM_t r_m^{-\alpha_L}\ge P_T,
\end{cases}
\end{equation}
where $r_m$ is the distance between serving BS and UE $u$, and $\alpha_L$ is the LoS pathloss exponent.

For UEs in $\mathcal U_1$ and $\mathcal U_2$, the serving BS uses its $K$
associated RISs to assist both UE positioning and communication. The
received communication power is modeled as the non-coherent combination of
the $K$ cascaded BS--RIS--UE links, while the positioning Fisher Information Matrix (FIM) is obtained by
accumulating the contributions from the corresponding RIS-assisted sensing
paths. For UEs in $\mathcal U_3$, positioning is performed using cooperative
sensing observations from $M$ LoS BSs, whereas communication is carried out
through the direct link from the nearest BS.

\subsection{Communication Model}
For RIS-assisted UEs, the desired communication signal at UE $u$ from the $k$-th RIS is given by :
\begin{equation}
y_{m,u,k}^{\mathrm{R},\mathrm{c}}=\sqrt{P_c} r_{m, k}^{-\alpha_L / 2} r_{k, u}^{-\alpha_L / 2}\mathbf{g}_{m, k,u}^H \mathbf{w}_m^c s_m^c,
\end{equation}
where $P_c$ is BS transmit power for communication.  $r_{m,k}$ and $r_{k,u}$ denote the distances from $\mathrm{BS}_m$ to $\mathrm{RIS}_k$ and from $\mathrm{RIS}_k$ to $\mathrm{UE}_u$, respectively, $\mathbf{g}_{m, k,u}^H \triangleq \mathbf{h}_{k, u}^H \boldsymbol{\Theta} \mathbf{H}_{m, k} \in \mathbb{C}^{1 \times N_t}$ is the cascaded $\text{BS}_m$-$\text{RIS}_k$-$\text{UE}_u$ channel, and  $\mathbf w_m^c$ denotes the communication transmit beamforming vector. $s_m^c$ denotes the information signal.

Considering the non-coherent combining of the received signals from the K RISs, the SINR of RIS-assisted UEs is given by:
\begin{equation}
\label{sinrcR}
\gamma_{m,u}^{\mathrm{R},\mathrm{c}}=\frac{\sum_{k=1}^KP_c \left(r_{m,k}\cdot r_{k,u} \right)^{- \alpha_L} \left|\mathbf{g}_{m, k,u}^H \mathbf{w}_m^c\right|^2}{I_c+\sigma_c^2},
\end{equation}
where $\sigma_c^2$ denotes the additive white Gaussian noise power, and
\begin{align}
\label{Ic}
&I_c=\sum_{z \in \Phi_m \backslash m} P_c r_{z, u}^{-\alpha_i}\left|\mathbf{f}_{z, u}^H \mathbf{w}_z^c\right|^2 \nonumber \\
&\hspace{1.5cm}+\sum_{z \in \Phi_m \backslash m} \sum_{k=1}^K P_c r_{z, k}^{-\alpha_L} r_{k_z, u}^{-\alpha_i}\left|\mathbf{f}_{z, k, u}^H \mathbf{w}_z^c\right|^2,
\end{align}
where $\mathbf{f}_{z,u}$ and $r_{z,u}$ are the channel vector and the distance from BS $z$ to UE $u$. $r_{z,k}$ and $r_{k_z,u}$ are the distance from BS $z$ to its associated $k$-th RIS, and the distance from the $k$-th RIS to UE $u$. $\mathbf{f}_{z,k,u}$ is the interfering RIS channel vector.

Following \cite{10387228}, the BS--RIS channel is assumed to be LoS, while the RIS--UE channel follows Rician fading. Specifically, the BS--RIS channel matrix is modeled as: $ \mathbf H_{m,r}=\mathbf a_R(\phi_R)\mathbf a_B^H(\phi_B)
\in\mathbb C^{N\times M_t}$, where $\mathbf a_R(\phi_R)\in\mathbb C^{N\times 1}$ and
$\mathbf a_B(\phi_B)=\left[1,e^{j\pi\cos(\phi_B)},\ldots,e^{j\pi(M_t-1)\cos(\phi_B)}\right]^T\in\mathbb C^{M_t\times 1}$
denote the RIS and BS array responses, respectively. The subchannel from the BS to the $n$-th RIS element is given by
\begin{equation}
\label{hmrn}
\mathbf h_{m,r,n}^T
=
a_{R,n}(\phi_R)
\mathbf a_B^H(\phi_B)
\in\mathbb C^{1\times M_t},
\end{equation}
The unit-norm communication beamformer is chosen as: $\mathbf{w}_m^c\left(\phi_B\right)=\frac{1}{\sqrt{M_t}} \mathbf{a}_{B}\left(\phi_B\right)$.  The $n$-th RIS-UE channel coefficient is modeled as
\[
h_{r,u,n} = \sqrt{\frac{{K_c}}{1+{K_c}}} \tilde{h}_n + \sqrt{\frac{1}{1+{K_c}}} \hat{h}_n,
\]
where $\tilde{h}_n$ is the LoS component with $|\tilde{h}_n| = 1$, and $\hat{h}_n \sim \mathcal{CN}(0,1)$.

Define $S_r \triangleq\left|\mathbf{g}_{m, k,u}^H \mathbf{w}_m^c\right| $. For each RIS, by adopting the optimal phase-shift design \cite{9440664}, the signals reflected by its elements are coherently combined, yielding:
\begin{equation}
\label{sr}
S_r=\sum_{n=1}^N\left|\mathbf{h}_{m, r, n}^T \mathbf{w}_m^c\right|\left|h_{r, u, n}\right|=\sqrt{M_t} \sum_{n=1}^N\left|h_{r, u, n}\right| .
\end{equation}
Using Gamma moment matching, $S_r^2 \sim \Gamma(\kappa_r, \omega_r)$, where $\kappa_r = (\mathbb{E}[S_r^2])^2/\mathrm{Var}(S_r^2)$ and $\omega_r = \mathrm{Var}(S_r^2)/\mathbb{E}[S_r^2]$, where
\begin{align}
&\mathbb{E}\left[S_r^2\right] = M_t\left(N m_2+N(N-1) m_1^2\right) \\
&\operatorname{Var}\left(S_r^2\right) = M_t^2\left[N m_4+4 N(N-1) m_3 m_1+3 N(N-1) m_2^2 \right. \nonumber \\
&\qquad \left. +6 N(N-1)(N-2) m_2 m_1^2 \right. \nonumber \\
&\qquad \left. +N(N-1)(N-2)(N-3) m_1^4\right] - \left(\mathbb{E}\left[S_r^2\right]\right)^2,
\end{align}
with
\begin{align}
\label{mq}
m_q=\left(\frac{1}{K_c+1}\right)^{q / 2} \Gamma\left(1+\frac{q}{2}\right) L_{q / 2}\left(-K_c\right), \quad q=1,2,3,4 .
\end{align}

Fig. \ref{Sr2} validates the proposed Gamma moment-matching approximation for the RIS-assisted serving channel.

For the inter-cell direct interference of  $I_u$, since $\mathbf{f}_{z, u} \sim\mathcal{C N}\left(\mathbf{0}, \mathbf{I}_{N_t}\right)$, we have $\mathbf{f}_{z, u}^H \mathbf{w}_z^{\mathrm{c}} \sim \mathcal{C} \mathcal{N}(0,1)$, and thus $\left|\mathbf{f}_{z, u}^H \mathbf{w}_z^{\mathrm{c}}\right|^2 \sim \operatorname{Exp}(1)$ .

For the inter-cell RIS-reflected interference of $I_u$,
\begin{align}
\label{fzR}
\left|\mathbf{f}_{z, R} \mathbf{w}_z^c\right|=\sum_{n=1}^N\left|h_{z, r, n}\right|\left|h_{r, u, n}\right| e^{j \theta_{z, n}}=\sqrt{M_t}\sum_{n=1}^{N}\left|h_{r, u, n}\right| e^{j \theta_{z, n}},
\end{align}
where $\theta_{z, n} \stackrel{i . i . d .}{\sim} \text { U}[-\pi, \pi)$. $\left|\mathbf{f}_{z, R} \mathbf{w}_z^c\right|^2$ is approximated as an exponential random variable with mean $M_tN$.

For UEs with direct transmission, the desired communication signal received at UE u is:
\begin{equation}
\label{yucL}
\mathbf{y}_{m,u}^{\mathrm{D},\mathrm{c}}=\sqrt{P_c}\left(r_{m, u}\right)^{-\alpha_L/2} \mathbf{g}_{m, u}^{H} \mathbf{w}_m^c s_m^c,
\end{equation}
where $\mathbf g_{m,u}$ and $r_{m,u}$ denote the channel vector and distance between serving BS $m$ and UE $u$, respectively.

The communication SINR of direct transmission UEs can be expressed as:
\begin{equation}
\label{sinrcD}
\gamma_{m,u}^{\mathrm{D},\mathrm{c}}=\frac{P_c r_{m,u} ^{- \alpha_L} \left|\mathbf{g}_{m, u}^H \mathbf{w}_m^c\right|^2}{I_c+\sigma_c^2},
\end{equation}
where $I_c$ are expressed in (\ref{Ic}).

The BS-UE direct transmission channel is assumed to be Rician channel, and $\mathbf{w}_m^C={\mathbf{g}_{m, u}}/{\left\|\mathbf{g}_{m, u}\right\|}$, then we can get $\left|\mathbf{g}_{m, u}^{H} \mathbf{w}_m^C\right|^2 \sim \frac{1}{2(1+{K_c})} \chi_{2 M_t}^{\prime 2}\left(2 {K_c} M_t\right)$.
The effective channel gain $G_{m,u}^D=\left|\mathbf{g}_{m,u}^H\mathbf{w}_m^C\right|^2$ is approximated by the Gamma moment-matching method as $\left|\mathbf{g}_{m,u}^H\mathbf{w}_m^C\right|^2 \sim \Gamma(\kappa_D,\omega_D)$, where $\kappa_D={M_t(1+K_c)^2}/{(1+2K_c)}$ and $\omega_D={(1+2K_c)}/{(1+K_c)^2}$.

Fig. \ref{Gmu} compares the Monte Carlo results, the exact noncentral chi-square distribution, and the Gamma approximation.

\subsection{Sensing Model}
In RIS-assisted sensing scenarios,  the target UE is sensed via RISs surrounding  the associated BS. Specifically, the sensing signal propagates along the round-trip cascaded path: $\mathrm{BS}_m \rightarrow \mathrm{RIS}_k \rightarrow$ target $u \rightarrow \mathrm{RIS}_k \rightarrow \mathrm{BS}_m$.
The baseband echo signal received at the sensing BS from the $k$-th RIS after matched filtering and beamforming can be expressed as:
\begin{align}  y_{m,u,k}^{\mathrm{R},\mathrm{s}}&=|\kappa|\sqrt{P_s}r_{m,k}^{-\alpha_L/2}r_{k,u}^{-\alpha_L/2}r_{u,k}^{-\alpha_L/2}r_{k,m}^{-\alpha_L/2} \nonumber \\
 &\hspace{1cm}\times\left(\mathbf{v}_m^s\right)^H \mathbf{g}_{u, k, m}\mathbf{g}_{m, k, u}^H \mathbf{w}_m^ss_m^s,
\end{align}
where $|\kappa|$ denotes the  radar cross section (RCS) coefficient of the target,  $P_s$ is BS transmit power for sensing.  $r_{m,k}$ and $r_{k,u}$ are distance between $\text{BS}_m$ and $\text{RIS}_k$, and $\text{RIS}_k$ and $\text{UE}_u$. $\mathbf g_{m,k,u}^H
\triangleq
\mathbf h_{k,u}^H \boldsymbol{\Theta}_k \mathbf H_{m,k}
\in \mathbb C^{1\times M_t}$ is the cascaded $\text{BS}_m$-$\text{RIS}_k$-$\text{UE}_u$ channel, and  $\mathbf g_{u,k,m}
\triangleq
\mathbf H_{k,m}^H \boldsymbol{\Theta}_k^H \mathbf h_{u,k}
\in \mathbb C^{M_r\times 1}$ is the cascaded $\text{UE}_u$-$\text{RIS}_k$-$\text{BS}_m$ channel.   $\mathbf w_m^s$ and $\mathbf v_m^s$ denote the sensing transmit and receive beamforming vector  respectively.

For non-coherent signal combining, the sensing SINR of RIS-assisted UEs can be expressed as:
\begin{align}
&\gamma_{m,u}^{\mathrm{R},\mathrm{s}}= \nonumber \\
&\frac{\sum_{k=1}^K|\kappa|^2 P_s\left(r_{m, k} r_{k, u}\right)^{-2\alpha_L}\left|g_{m, k,u}^H w_m^s\right|^2\left|(\mathbf v_m^s)^Hg_{u, k,m} \right|^2}{I_{s,M}+I_{s,R}+I_{s,M}^Q+I_{s,R}^Q+\sigma_s^2},
\end{align}
where $\sigma_s^2$ denotes the additive white Gaussian noise power.
The terms $I_{s,M}$ and $I_{s,R}$ denote the direct and RIS-reflected
inter-cell sensing interference, respectively. Moreover, $I_{s,M}^Q$
and $I_{s,R}^Q$ denote the direct and RIS-mediated sensing interference
caused by non-target objects, respectively. They are given by:

\begin{align}
I_{s,M}
&=
\sum_{z\in\Phi_m\setminus\{m\}}
P_s r_{z,m}^{-\alpha_i}
\left|(\mathbf v_m^s)^H
 \mathbf{F}_{z, m}\mathbf w_z^s
\right|^2 . \nonumber
\end{align}

\begin{align}
I_{s,R}
&=
\sum_{z\in\Phi_m\setminus\{m\}}
\sum_{k=1}^{K}
P_s
r_{z,k}^{-\alpha_L}
r_{k,m}^{-\alpha_i}
\left|(\mathbf v_m^s)^H
\mathbf F_{z,k,m}\mathbf w_z^s
\right|^2 . \nonumber
\end{align}

\begin{align}
I_{s,M}^Q
&=
\sum_{q=1}^{Q}
P_s|\kappa|^2
r_{m,q}^{-2\alpha_i}
\left|
\left(\mathbf v_m^s\right)^H
\mathbf f_{q,m}
\right|^2
\left|
\mathbf f_{m,q}^H
\mathbf w_m^s
\right|^2 . \nonumber
\end{align}

\begin{align}
\label{IsRQ_power}
I_{s,R}^Q
&=
\sum_{q=1}^{Q}
\sum_{k=1}^{K}
P_s|\kappa|^2
r_{m,k}^{-2\alpha_L}
r_{k,q}^{-2\alpha_i}
\left|
\left(\mathbf v_m^s\right)^H
\mathbf f_{q,k,m}
\right|^2
\left|
\mathbf f_{m,k,q}^H
\mathbf w_m^s
\right|^2 .
\end{align}
$\left|(\mathbf v_m^s)^H
 \mathbf{F}_{z, m}\mathbf w_z^s
\right|^2 \sim \operatorname{Exp}(1)$; $\left|(\mathbf v_m^s)^H
\mathbf F_{z,k,m}\mathbf w_z^s
\right|^2\sim \operatorname{Exp}(M_tN) $; $\left|
\left(\mathbf v_m^s\right)^H
\mathbf f_{q,m}
\right|^2=
\left|
\mathbf f_{m,q}^H
\mathbf w_m^s
\right|^2\sim \operatorname{Exp}(1)$; $\left|
\left(\mathbf v_m^s\right)^H
\mathbf f_{q,k,m}
\right|^2=
\left|
\mathbf f_{m,k,q}^H
\mathbf w_m^s
\right|^2 \sim \operatorname{Exp}(M_tN)$.

For the DT case, the target UE is cooperatively sensed by $M$ LoS BSs. For the $m$-th sensing BS, the received echo signal is given by
$\mathrm{BS}_m \rightarrow$ target $u  \rightarrow \mathrm{BS}_m$.
The desired baseband echo signal received at the sensing BS after matched filtering and beamforming can be expressed as:
\begin{align}
y_{m,u}^{\mathrm{D},\mathrm{s}}&=\sqrt{P_s} |\kappa| r_{m, u}^{-\alpha_L}\left(\mathbf{v}_m^s\right)^H \mathbf{g}_{u, m} \mathbf{g}_{m, u}^H \mathbf{w}_m^s s_m^s,
\end{align}

The sensing SINR of direct transmission UEs can be expressed as:
\begin{equation}
\label{sinrsD}
\gamma_{m,u}^{\mathrm{D},\mathrm{s}}=\frac{\sum_{m=1}^M P_s\left|\kappa\right|^2 r_{m, u}^{-2 \alpha_L}\left|\mathbf{g}_{m, u}^H \mathbf{w}_m^s\right|^2\left|\left(\mathbf{v}_m^s\right)^H \mathbf{g}_{u, m}\right|^2}{I_{s,M}+I_{s,R}+I_{s,M}^Q+I_{s,R}^Q+\sigma_s^2}.
\end{equation}
\subsection{Sensing Interference Mitigation Scheme}
Different from communication interference observed at UEs, sensing
interference is received at radar-enabled BSs. Therefore, to mitigate the
potentially dominant RIS-mediated sensing leakage, we adopt an RIS-based
null-steering strategy, termed RIS-IS, which places nulls toward
non-target objects and nearby non-serving BSs within radius $X$.
Let $\mathbf u_A=\mathbf a_A/|\mathbf a_A|$ denote the normalized RIS steering vector towards the intended sensing target, and let $\mathbf U_Q=[\mathbf u_1,\ldots,\mathbf u_Q]$ collect the normalized steering vectors of the $Q$ non-intended targets. To further mitigate RIS-induced cross-BS sensing interference, define $\mathcal B_m(X)={j\in\Phi_m\setminus{m}:|\mathbf x_j-\mathbf x_m|\le X}$ as the set of neighboring BSs within radius $X$ of BS $m$, and let $\mathbf U_B(X)=[\mathbf u_{b,j}]_{j\in\mathcal B_m(X)}$ collect their normalized steering vectors. The overall protected-direction matrix is then $\mathbf U_Z(X)=[\mathbf U_Q,\mathbf U_B(X)]$.

For tractability, we first consider a relaxed null-steering design, where the RIS response is modeled as a unit-norm beamforming vector with both amplitude and phase control. The projection matrix onto the null space of the protected directions is $\mathbf P_\perp(X)=\mathbf I-\mathbf U_Z(X)(\mathbf U_Z^H(X)\mathbf U_Z(X))^\dagger\mathbf U_Z^H(X)$, where $(\cdot)^\dagger$ denotes the Moore--Penrose inverse. The corresponding relaxed one-way target-gain retention factor is $\bar{\eta}_s(X)=\mathbf u_A^H\mathbf P_\perp(X)\mathbf u_A$. Since a practical RIS has a diagonal phase-shift matrix $\boldsymbol{\Theta}=\operatorname{diag}(e^{j\theta_1},\ldots,e^{j\theta_N})$, its feasible set is a subset of the relaxed unit-norm beamforming set. Hence, the achievable phase-only gain retention factor satisfies $\eta_s^{\rm ph}(X)\le \bar{\eta}_s(X)$, which means that $\bar{\eta}_s(X)$ serves as an upper bound on the practical RIS gain retention factor.

Under the large-$N$ independent steering-vector approximation, this relaxed upper bound can be further approximated as $\bar{\eta}_s(X)\approx \left[1-\frac{Q+|\mathcal B_m(X)|}{N}\right]^+$. If the BSs follow a PPP with density $\lambda_m$, then $|\mathcal B_m(X)|$ can be replaced by its mean $\lambda_m\pi X^2$, yielding $\bar{\eta}_s(X)\approx \left[1-\frac{Q+\lambda_m\pi X^2}{N}\right]^+$, where $[x]^+=\max(x,0)$.

\section{Sensing  Performance in ISAC Networks}
\label{sec:coverage probability sensing}
In this section, we develop an analytical framework based on stochastic geometry to derive tractable mathematical expressions for the sensing performance in terms of CRLB.

\subsection{CRLB  of RIS-assisted UEs}
This subsection derives the positioning CRLB for RIS-assisted target UEs in ISAC networks.

For a non-coherent MIMO radar, the echoes from different transmit-receive paths are independent, and the total positioning FIM is
the sum of the per-path FIMs, i.e., $\mathbf{F}_A= \sum_{k=1}^K \mathbf{F}_{k}$, where $\mathbf{F}_{k}=8 \pi^2 B_s^2 \mathrm{SNR}_{m,k,u }\left(\nabla_{\psi_t} \tau_{m, k,u}\right)\left(\nabla_{\psi_t} \tau_{m, k,u}\right)^T$ \cite{5571900}, the indices $m$, $k$ and $u$ denote the transmitter index, RIS index and the target index, respectively. Accordingly, $\tau_{m,k,u}$ and $SNR_{m,k,u}$ represent the propagation delay and the received SNR of the RIS-assisted sensing link. $B_s$ denotes the root-mean-square bandwidth of the sensing waveform. $\nabla_{\psi_t} \tau_{m,k,u}$ is the gradient of time delay with respect to target location, and can  be expressed as:
$\nabla_{\psi_t} \tau_{m,k,u}=-\frac{2}{c} \mathbf{u}_{u, k}$, where $\mathbf{u}_{u, k}$ is the unit vector from the target $u$ to the $k$-th RIS.

Then, $\mathbf{F}_k$ can be written as:
\begin{equation}
\mathbf{F}_k=\omega\left(\rho_k,\theta_k\right)\left[\begin{array}{cc}
u_x^2\left(\theta_k\right) & u_x\left(\theta_k\right) u_y\left(\theta_k\right) \\
u_x\left(\theta_k\right) u_y\left(\theta_k\right) & u_y^2\left(\theta_k\right)
\end{array}\right] ,
\end{equation}
where $\omega\left(\rho_k,\theta_k\right)=\zeta_N \rho_k^{-2 \alpha_{L}} R_k^{-2 \alpha_{L}}$, $\rho_k$ is the distance between BS and $RIS_k$, $R_k$ is the distance between $RIS_k$ and the UE.

Motivated by the dual-timescale property of ISAC channels, where sensing-related path state information (PSI) evolves more slowly than the composite CSI required for communication~\cite{10753427}, we characterize the sensing link using a long-term average per-pulse SINR~\cite{9484824}. For tractability, the small-scale RIS sensing gains and interference powers are replaced by their statistical averages. The effective FIM coefficient under RIS-IS is then given by:
\begin{equation}
\label{zetaNeta}
\zeta_N(X)
=
\frac{
32|\kappa|^2\pi^2B_s^2P_s
\bar{\eta}_s^2(X)
\bar G_{m,k,u}\bar G_{u,k,m}
}{
c^2\left(
\mathbb E[I_{s,M}]
+
\mathbb E[I_{s,R}^{X}]
+
\mathbb E[I_{s,M}^{Q}]
+
\sigma_s^2
\right)
},
\end{equation}
where $c$ is the speed of light, $\bar{\eta}_s(X)$ is the one-way RIS target-gain retention factor, and $\bar G_{m,k,u}$ and $\bar G_{u,k,m}$ denote the average forward and backward RIS sensing gains, respectively.

Without loss of generality, suppose that the serving BS be located at the origin, the target UE at $(d,0)$.
The $RIS_k$--UE distance is: $R_k(\theta)=\sqrt{\rho_k^2+d^2-2 \rho_k d \cos \theta}$, and the components of $\mathbf u_{u,k}$ are: $u_{k,x}(\theta)=\frac{\rho_k \cos \theta_k-d}{R_k(\theta_k)};$ $u_{k,y}(\theta)=\frac{\rho_k \sin \theta_k}{R_k(\theta_k)}$. Then, the CRLB of the sensed location of an RIS-assisted UE can be expressed as:
\begin{align}
\label{trfA-1}
&\mathrm{CRLB}^R=\operatorname{tr}\left(\mathbf{F}_A^{-1}\right) =\frac{F_{xx}+F_{yy}}{F_{xx} F_{yy}-F_{xy}^2}  \\
\label{CRLBN}
&=\mathbb{E}_{\left\{\left(\rho_k, \theta_k\right)\right\}}\left[\frac{\sum_{k=1}^K \omega\left(\rho_k, \theta_k\right)}{\sum_{1 \leq i<j \leq K} \omega\left(\rho_i, \theta_i\right) \omega\left(\rho_j, \theta_j\right) \sin ^2\left(\varphi_i-\varphi_j\right)}\right],
\end{align}
where $\varphi_k$ is the  direction angle from the UE to the $k$-th RIS, and $\varphi_k=\varphi\left(\rho_k, \theta_k\right)=\operatorname{atan2} \left(\rho_k \sin \theta_k, \rho_k \cos \theta_k-d\right) $, and $K\geq3$.

\begin{proposition}
    \label{lemma:expected_crlb_ratio}
Consider a target UE located at a distance $d$ from its serving BS and assisted by ($K\geq 3$) RISs. Assuming that the RIS azimuth angles are independent and uniformly distributed over [0,2$\pi$),  adopting the denominator-concentration approximation, the expected CRLB  can be approximated as
\begin{align}
\mathbb{E}\!\left[\operatorname{tr}\left(\mathbf F_A^{-1}\right)\right]
&\approx
\frac{
\mathbb{E}\!\left[\sum_{k=1}^{K}\omega_k\right]
}{
\mathbb{E}\!\left[
\sum_{1\leq i<j\leq K}
\omega_i\omega_j\sin^2(\varphi_i-\varphi_j)
\right]
} \nonumber\\
&\approx
\frac{
\sum_{k=1}^{K}\left(A_{x,k}+A_{y,k}\right)
}{
\sum_{1\leq i<j\leq K}
\left(A_{x,i}A_{y,j}+A_{y,i}A_{x,j}\right)
},
\label{eq:expected_crlb_ratio}
\end{align}
and
\begin{align}
\label{Axk}
A_{x, k}&=\mathbb{E}_\theta\left[\omega_k(\theta) u_x^2(\theta)\right]=\frac{\zeta_N \bar{\rho}_k^{-4}}{2} \frac{2 d^2+\bar{\rho}_k^2}{\left|d^2-\bar{\rho}_k^2\right|^3},
\end{align}
\begin{equation}
\label{Ayk}
A_{y, k}=\mathbb{E}_\theta\left[\omega_k(\theta) u_y^2(\theta)\right] =\frac{\zeta_N \bar{\rho}_k^{-4}}{2} \frac{\bar{\rho}_k^2}{\left|d^2-\bar{\rho}_k^2\right|^3},
\end{equation}
for \(\bar{\rho}_k\neq d\) and $\alpha_L=2$. Moreover,
\begin{align}
\label{eq:mean_ordered_rho}
\bar{\rho}_k&=\mathbb{E}\left[\rho_k\right]=\int_0^1  \frac{\sqrt{\rho_0^2+\left(R^2-\rho_0^2\right) t}K!}{(k-1)!(K-k)!} t^{k-1}(1-t)^{K-k} d t \nonumber \\
&\approx \sqrt{\rho_0^2+\left(R^2-\rho_0^2\right) \frac{k}{K+1}}
\end{align}
\end{proposition}

\begin{proof}
    Please see Appendix (\ref{proofp1}).
\end{proof}

\begin{proposition}
\label{propcrlbound}
For $\alpha_L=2$ and $K\geq 3$, the mean-FIM-based positioning CRLB lower
bound for RIS-assisted UEs is given by
\[
\underline{\mathrm{CRLB}}^{R}
=
\operatorname{tr}
\left(
\left(
\mathbb E[\mathbf F_A]
\right)^{-1}
\right)
=
\frac{1}{\sum_{k=1}^{K}A_{x,k}}
+
\frac{1}{\sum_{k=1}^{K}A_{y,k}} .
\]
Furthermore, this quantity provides a lower bound for the expected CRLB, i.e.
\[
    \underline{\mathrm{CRLB}}^{R}
\le
\mathbb E
\left[
\operatorname{tr}
\left(
\mathbf F_A^{-1}
\right)
\right].
\]
\end{proposition}

\begin{proof}
Please see Appendix (\ref{proofp2}).
\end{proof}

\begin{proposition}
\label{prop:crlb_divergence_large_d}
For $\alpha_L=2$, $\underline{\mathrm{CRLB}}^{R}$ satisfies
\begin{equation}
\underline{\mathrm{CRLB}}^{R}
\sim
\frac{2}
{\zeta_N\sum_{k=1}^{K}\bar{\rho}_k^{-2}}d^6,
\qquad d\to\infty .
\end{equation}
Therefore, $\underline{\mathrm{CRLB}}^{R}$ grows asymptotically as $d^6$, and:
\begin{equation}
\lim_{d\to\infty}\underline{\mathrm{CRLB}}^{R}=\infty .
\end{equation}
\end{proposition}

\begin{proof}
Please see Appendix (\ref{proofp3}).
\end{proof}

\subsection{CRLB of direct transmission UEs}
For UEs served by BS direct transmission, we assume that $M$ LOS BSs collaborate in joint positioning, and FIM can be expressed as:
\begin{equation}
\label{FADT}
\mathbf{F}_A=\sum_{m=1}^M \left|\kappa\right|^2\omega_m\left[\begin{array}{cc}
\cos ^2 \theta_m & \cos \theta_m \sin \theta_m  \\
\cos \theta_m \sin \theta_m & \sin ^2 \theta_m
\end{array}\right],
\end{equation}
where $\theta_m$ is the angle of target $u$ respect to the m-th positioning BS, and $\omega_m=\zeta_L r_m^{-2 \alpha_L}$. Similar to (\ref{zetaNeta}), $\zeta_L$ can be written as:
\begin{align}
\zeta_L=\frac{32|\kappa|^2 \pi^2 B_s^2 P_s  M_t  M_r   }{ (I_{s, M}+I_{s, R}+I_{s, M}^Q+\sigma_s^2) \cdot c^2}.
\end{align}

Then, the CRLB of the sensed location of a DT UE can be expressed as:
\begin{align}
\label{CRLBD}
\mathrm{CRLB}^D&=\left[\operatorname{tr}\left(\mathbf{F}_A^{-1}\right)\right]=\frac{F_{x x}+F_{y y}}{F_{x x} F_{y y}-F_{x y}^2} \nonumber \\
&=\mathbb{E}_{\left\{r_m, \theta_m\right\}}\left[\frac{\sum_{m=1}^M \omega_m}{\sum_{1 \leq i<j \leq M} \omega_i \omega_j \sin ^2\left(\theta_i-\theta_j\right)}\right] .
\end{align}

\begin{lemma}
\label{lemmaCRLBDT}
Consider $M (M\geq 3)$ cooperative LOS BSs in positioning,
assume that the angular directions $\{\theta_m\}_{m=1}^{M}$ are independently and uniformly distributed over $[0,2\pi)$,
then the expected CRLB of LOS UEs can be expressed as:
\begin{align}
\label{CRLB_theory}
\mathrm{CRLB}^D_{\theta}
&=
\frac{4}{S}
\int_{0}^{1}
\frac{f_U(u)}{1-u^2}
\,du,
\end{align}
where $S=\sum_{m=1}^{M}\omega_m$, $\omega_m=\zeta_L \bar r_m^{-2\alpha_L}$, and
$U
=
\left|
\sum_{m=1}^{M}
q_m e^{j2\theta_m}
\right|$, $f_U(u)$ denotes the probability density function of $U$. Equivalently, $f_U(u)$ can be represented by the Hankel transform
\begin{align}
f_U(u)
=
u
\int_{0}^{\infty}
J_0(ut)
\prod_{m=1}^{M}
J_0(q_m t)
\,t\,dt,
\qquad 0\le u\le 1,
\end{align}
where $J_0(\cdot)$ is the zeroth-order Bessel function of the first kind, and $q_m=\omega_m/S$.

In the considered direct sensing scenario, the serving BS is fixed at distance \(d\), namely $r_1=d$. Thus, $\omega_1=\zeta_L d^{-2\alpha_L}$.
For the remaining cooperative LOS BSs, using the deterministic equivalent distances \(\bar r_m\), \(m=2,\ldots,M\), gives
\begin{equation}
\label{omegam}
\omega_m
\approx
\zeta_L \bar r_m^{-2\alpha_L},
\qquad m=2,\ldots,M.
\end{equation}

Since the LoS BSs form an inhomogeneous PPP with distance-dependent density \(\lambda_m e^{-\beta r}\),
\begin{align}
\label{Erm}
\mathbb{E}\left[r_m \right]=\frac{\int_d^{\infty} r \frac{\Lambda_d(r)^{m-2} e^{-\Lambda_d(r)}}{\Gamma(m-1)} 2 \pi \lambda_m r e^{-\beta r} d r}{1-e^{-\Lambda_d(\infty)} \sum_{\ell=0}^{m-2} \frac{\Lambda_d(\infty)^{\ell}}{\ell!}},
\end{align}
where $\Lambda_d(r)=\frac{2 \pi \lambda_m}{\beta^2}\left[(1+\beta d) e^{-\beta d}-(1+\beta r) e^{-\beta r}\right]$
\end{lemma}

\begin{proof}
    Please see Appendix (\ref{proofl1}).
\end{proof}

\begin{proposition}
\label{propCRLBLB}
Consider a typical target UE served through direct transmission and cooperatively sensed by \(M\) LOS BSs,  the expected CRLB of the target UE admits the following lower-bound approximation:
\begin{align}
\label{eq:crlb_direct_r1d_general}
&\mathbb E
\left[
\operatorname{tr}
\left(
\mathbf F_A^{-1}
\right)
\right]
\geq
\underline{\mathrm{CRLB}}^D
\nonumber\\
&\triangleq
\frac{
2\left[
d^{-2\alpha_L}
+
\sum_{m=2}^{M}
\bar r_k^{-2\alpha_L}
\right]
}{
\zeta_L
\left[
\sum_{m=2}^{M}
d^{-2\alpha_L}
\bar r_m^{-2\alpha_L}
+
\sum_{2\le i<j\le M}
\bar r_i^{-2\alpha_L}
\bar r_j^{-2\alpha_L}
\right]
}.
\end{align}
\end{proposition}

\begin{proof}
Please see Appendix (\ref{proofp4}).
\end{proof}

\begin{proposition}
\label{prop:direct_crlb_min_los}
When all LOS BSs participate in cooperative sensing, as the cooperation order $M$ tends to include all available LoS BSs,
the CRLB lower bound
of DT UEs satisfies:
\begin{align}
    \lim _{M \rightarrow \infty} \underline{\mathrm{CRLB}}^D=\frac{
2\left(d^{-2\alpha_{\mathrm L}}+A_d\right)
}{
\zeta_L
\left(
d^{-2\alpha_{\mathrm L}}A_d+\frac{A_d^2}{2}
\right)
},
\end{align}
where \(A_d\) can be expressed as
\begin{equation}
\label{eq:Ad_gamma}
A_d
=
2\pi\lambda_m
\beta^{2\alpha_{\mathrm L}-2}
\Gamma\left(2-2\alpha_{\mathrm L},\beta d\right).
\end{equation}
\end{proposition}

\begin{proof}
Please see Appendix (\ref{proofp5}).
\end{proof}

\section{Communication Performance in ISAC Networks}
\label{sec:communication performance}
 The communication coverage probability $P_{cov}(T)$ is defined as the probability that the received SINR  at the typical UE
is not less than a predefined threshold $T$. In this section,
 we will  calculate the   coverage probabilities $P_{cov}^R$ and $P_{cov}^D$  for RIS-assisted and DT UEs based on the SINR expressions in (\ref{sinrcR}) and (\ref{sinrcD})
respectively. The network coverage probability can be written as: $P_{\mathrm{cov}}^{\mathrm{net}}=P_1 P_{\mathrm{cov}}^{U_1}+P_2 P_{\mathrm{cov}}^{U_2}+P_3 P_{\mathrm{cov}}^{U_3}$, where $P_1$, $P_2$ and $P_3$ are defined in (\ref{associationprobability}).

\begin{lemma}
\label{lemma:association PDF}
Let $a=\pi\lambda_m$ and
$f_D(d)=2\pi\lambda_m d e^{-\pi\lambda_m d^2}$. The association
probabilities are given by
\begin{align}
\label{associationprobability}
P_1
&=
\int_0^\infty f_D(d)(1-e^{-\beta d})\,\mathrm d d
=
\frac{\beta\sqrt{\pi}}{2\sqrt a}
e^{\frac{\beta^2}{4a}}
\operatorname{erfc}\left(\frac{\beta}{2\sqrt a}\right),
\nonumber\\
P_2
&=
\int_{r_T}^{\infty} f_D(d)e^{-\beta d}\,\mathrm d d \nonumber\\
&=
e^{-ar_T^2-\beta r_T}
-
\frac{\beta\sqrt{\pi}}{2\sqrt a}
e^{\frac{\beta^2}{4a}}
\operatorname{erfc}
\left(
\sqrt a r_T+\frac{\beta}{2\sqrt a}
\right).
\nonumber\\
P_3&=1-P_1-P_2 ,
\end{align}
where $r_T=\left(P_cM_t/P_T\right)^{1/\alpha_L}$. The corresponding
serving-distance PDFs are
\begin{subequations}
\label{eq:serving_distance_pdfs}
\begin{align}
\label{eq:fD_U1}
f_{D|\mathcal U_1}(d)
&=
\frac{f_D(d)(1-e^{-\beta d})}{P_1},
\quad d>0,\\
\label{eq:fD_U2}
f_{D|\mathcal U_2}(d)
&=
\frac{f_D(d)e^{-\beta d}}{P_2},
\quad d>r_T,\\
\label{eq:fD_U3}
f_{D|\mathcal U_3}(d)
&=
\frac{f_D(d)e^{-\beta d}}{P_3},
\quad 0<d<r_T.
\end{align}
\end{subequations}
\end{lemma}

\subsection{Communication Performance of RIS-Assisted UEs}
Note that accurate phase alignment is critical for achieving coherent
array gain in RIS-assisted systems. Most existing works assume perfect
geometric information and ideal phase compensation across RIS elements,
which leads to a quadratic power gain with respect to the number of
reflecting elements. In practice, however, RIS phase configuration relies
on imperfect position estimates  or channel-parameter estimates, which induce
residual phase errors and degrade the coherent combining gain.

Following \cite{10720869}, the RIS-assisted received signal power with
phase errors can be written as
\begin{align}
&S_{R_i}^{\text {error }}= \nonumber \\
&P_c\left| \sum_{n=1}^{N} r_{m, k}^{-\alpha_L / 2} r_{k, u}^{-\alpha_i / 2}\left|\mathbf{h}_{m, r, n}^T \mathbf{w}_m^c\right|\left|h_{r, u, n}\right|e^{j\left(\theta_{m, n, u}+\Delta \theta_{m, n, u}\right)}\right|^2.
\end{align}

The residual phase error $\Delta\theta_{m,n,u}$ degrades the coherent
combining gain of the RIS-assisted link. Assuming
$\Delta\theta_{m,n,u}\sim\mathcal N(0,\sigma_\theta^2)$, we have
$\mathbb E[e^{j\Delta\theta}]=e^{-\sigma_\theta^2/2}$, and thus the
coherent power loss factor is
$\eta
=
\left|\mathbb E[e^{j\Delta\theta}]\right|^2
=
e^{-\sigma_\theta^2}$.

Let $\sigma_\perp^2$ denote the transverse positioning-error variance.
Using $\sigma_\phi^2\approx\sigma_\perp^2/d^2$ and the RIS steering phase
$(2\pi/\lambda)x\sin\phi$, the phase-error variance can be approximated
as~\cite{liao2013recursive}
\begin{equation}
\sigma_\theta^2
\approx
\frac{\sigma_\perp^2}{d^2}
\left(
\frac{2\pi D\cos\phi}{\lambda}
\right)^2 ,
\end{equation}
where $D$ is the RIS half-aperture and $\phi$ is the azimuth angle
relative to the RIS broadside direction. Under isotropic localization
errors, we approximate
$\sigma_\perp^2\approx \frac{\delta}{2}\operatorname{tr}(\mathbf C_{\rm CRLB})$,
where $\delta\geq1$ is the estimation-efficiency factor. Considering the
main-beam direction with $\cos\phi\approx1$, the RIS beam-alignment loss factor becomes
\begin{equation}
\eta^R(d)
=
\exp\left[
-
\frac{\delta \mathcal C^R(K,d)}{2d^2}
\left(
\frac{2\pi D}{\lambda}
\right)^2
\right],
\end{equation}
where $\mathcal C^R(K,d)=\operatorname{tr}(\mathbf C_{\rm CRLB})$ is
given in Proposition~\ref{lemma:expected_crlb_ratio}. Therefore, if
$G\sim\Gamma(\kappa_r,\omega_r)$ denotes the RIS-assisted channel gain
under perfect positioning, the gain under positioning error is modeled as
\begin{equation}
G_P
=
\eta^R(d)G
\sim
\Gamma\left(\kappa_r,\eta^R(d)\omega_r\right).
\end{equation}

\begin{proposition}
\label{propPCN}
For RISs assisted UEs, the communication coverage probability is expressed as:
\begin{align}
\label{PCN}
 & P_{cov}^R =  \nonumber \\
 & \frac{1}{2}+\frac{1}{\pi} \int_0^{\infty} \int_0^{\infty} \frac{\operatorname{Im}\left[\mathcal{L}_{S_{R}}(-\mathrm{i} \omega)\mathcal{L}_{I}(\mathrm{i} \omega T) \mathrm{exp}
\left(-i\omega T \sigma_c^2 \right)\right]}{\omega}\nonumber \\
&\hspace{132pt}\times f_D(d) d \omega d d,
\end{align}
where $f_D(d)$ are expressed in (\ref{eq:fD_U1}) for UEs in set $U_1$, and (\ref{eq:fD_U2}) for UEs in set $U_2$.
\begin{align}
&\mathcal{L}_{S_R}(s \mid d)=  \left[\frac{1}{R^2-\rho_0^2} \int_{\rho_0^2}^{R^2} \mathcal{J}(u) d u\right]^K,
\end{align}
when $\alpha_L=2$,
\begin{align}
   \mathcal{J}(u)=1+\sum_{m=1}^{\kappa_r}(-1)^m\binom{\kappa_r}{m} C^m D^{-m/2} P_{m-1}\!\left(\frac{A(u)}{D^{1/2}}\right),
\end{align}
where $D=A(u)^2-B(u)^2$, $A(u)=u\left(d^2+u\right)+C$, $B(u)=2 d u^{3 / 2}$, $C=s P_c \eta^R(d) \omega_r$. $\kappa_r$ and $\omega_r$ are expressed from (\ref{sr}) to (\ref{mq}).
\begin{align}
\label{LIsd}
&\mathcal{L}_I\left(s \mid d\right)= \nonumber \\
&\exp \left(-2 \pi \lambda_m \int_{d}^{\infty}\left[1-A_M(x, s)\left[A_R(x, s)\right]^K\right] x d x\right).
\end{align}
When $\alpha_L=2$,
\begin{align}
A_M(x, s)=\left[\frac{e^{-\beta x}}{1+s P_m  x^{-\alpha_L}}+\frac{1-e^{-\beta x}}{1+s P_m  x^{-\alpha_N}}\right].
\end{align}
\begin{align}
\mathcal{A}_R(x,s) = e^{-\beta x} H\left(C_L\right)+\left(1-e^{-\beta x}\right) H\left(C_N\right),
\end{align}
where
\begin{equation}
H(C)=\frac{\left(R^2-\rho_0^2\right)-C \ln \left(\frac{R^2+C}{\rho_0^2+C}\right)}{R^2-\rho_0^2},
\end{equation}
and $C_L=s P_c h_R x^{-2}$,$C_N=s P_c h_R x^{-\alpha_N}$, $h_R=M_tN$ is explained in (\ref{fzR}).

\begin{proof}
Please see Appendix (\ref{proofp6}).

\end{proof}

\end{proposition}

\subsection{Communication Performance of DT UEs }
For DT UEs in set $\mathcal U_3$, which are directly served by their
nearest BSs, consider an $M_t$-element uniformly weighted ULA with
half-wavelength spacing. With unit-norm beamforming, the array gain as a
function of the actual departure angle $\theta$ and the steering angle
$\theta_0$ is given by~\cite{7279196}
\begin{equation}
G(\theta;\theta_0)
=
\frac{1}{M_t}
\frac{
\sin^2\left(\frac{M_t\pi}{2}(\cos\theta-\cos\theta_0)\right)
}{
\sin^2\left(\frac{\pi}{2}(\cos\theta-\cos\theta_0)\right)
},
\end{equation}
whose maximum is $G_{\max}=M_t$.

Due to imperfect geometric estimation, the beam may be misaligned. We
model the pointing error as
$\Delta\theta=\theta_0-\theta\sim\mathcal N(0,\sigma_\theta^2)$. For
small $\sigma_\theta$, a second-order expansion around
$\Delta\theta=0$ gives
\begin{equation}
G_P
\approx
G_{\max}
\left(
1-
\frac{\pi^2(M_t^2-1)}{12}
\sin^2\theta_0\,\sigma_\theta^2
\right).
\end{equation}
Averaging over $\theta_0\sim\mathrm U[0,\pi)$ yields
\begin{equation}
\label{DTETA}
\eta^D
=
1-
\frac{\pi^2(M_t^2-1)}{24}
\sigma_\theta^2 .
\end{equation}
Following the CRLB-based beam-misalignment model in~\cite{9723625}, the
pointing-error variance is approximated by
\begin{equation}
\sigma_\theta^2
\approx
\frac{\delta}{d^2}
\mathbf u_\perp^T
\mathbf C_{\mathrm{CRLB}}
\mathbf u_\perp
\approx
\frac{\delta}{2d^2}
\operatorname{tr}\left(\mathbf C_{\mathrm{CRLB}}\right),
\end{equation}
where $\delta\geq1$ is the estimation-efficiency factor and
$\mathbf C_{\mathrm{CRLB}}$ is given in
\eqref{CRLB_theory}.

\begin{proposition}
\label{propcoverageU3}
The communication coverage probability of DT UEs in set $U_3$ can be written as:
\begin{align}
    P_{cov}^D =\int_0^{r_T} \sum_{n=1}^{\hat{k}}(-1)^{n+1}\binom{\hat{k}}{n} \exp\left(
-a n
\frac{T d^{\alpha_L}\sigma_c^2}
{P_c\eta^D(d)\theta_G}
\right)  \nonumber \\
\mathcal{L}_I\left(\left.a n \frac{T d^{\alpha_L}}{P_c \eta^D(d) \theta_G} \right\rvert\, d\right) f_{D }(d) d d,
\end{align}
where $\hat{k}=\lceil \frac{M_t(1+\mathcal{K})^2}{1+2 \mathcal{K}}\rceil$, $\theta_G=\frac{1+2 \mathcal{K}}{(1+\mathcal{K})^2}$, $a=\hat{k}(\Gamma(\hat{k}+1))^{-1 / \hat{k}}$, $r_T={\frac{P_T}{P_mM_t}}^{-1/\alpha_L}$,  $\eta^D(d)$ is expressed in (\ref{DTETA}). $\mathcal{L}_I\left(s \mid d\right)$ is expressed in (\ref{LIsd}). $f_D(d)$ is expressed in (\ref{eq:fD_U3}).

\begin{proof}
Please see Appendix (\ref{proofp7}).
\end{proof}

\end{proposition}
\section{Numerical and Simulation Results}
\label{sec:numerical results}
\begin{figure}[!ht]
  \begin{center}
  \includegraphics[width=0.95\linewidth]{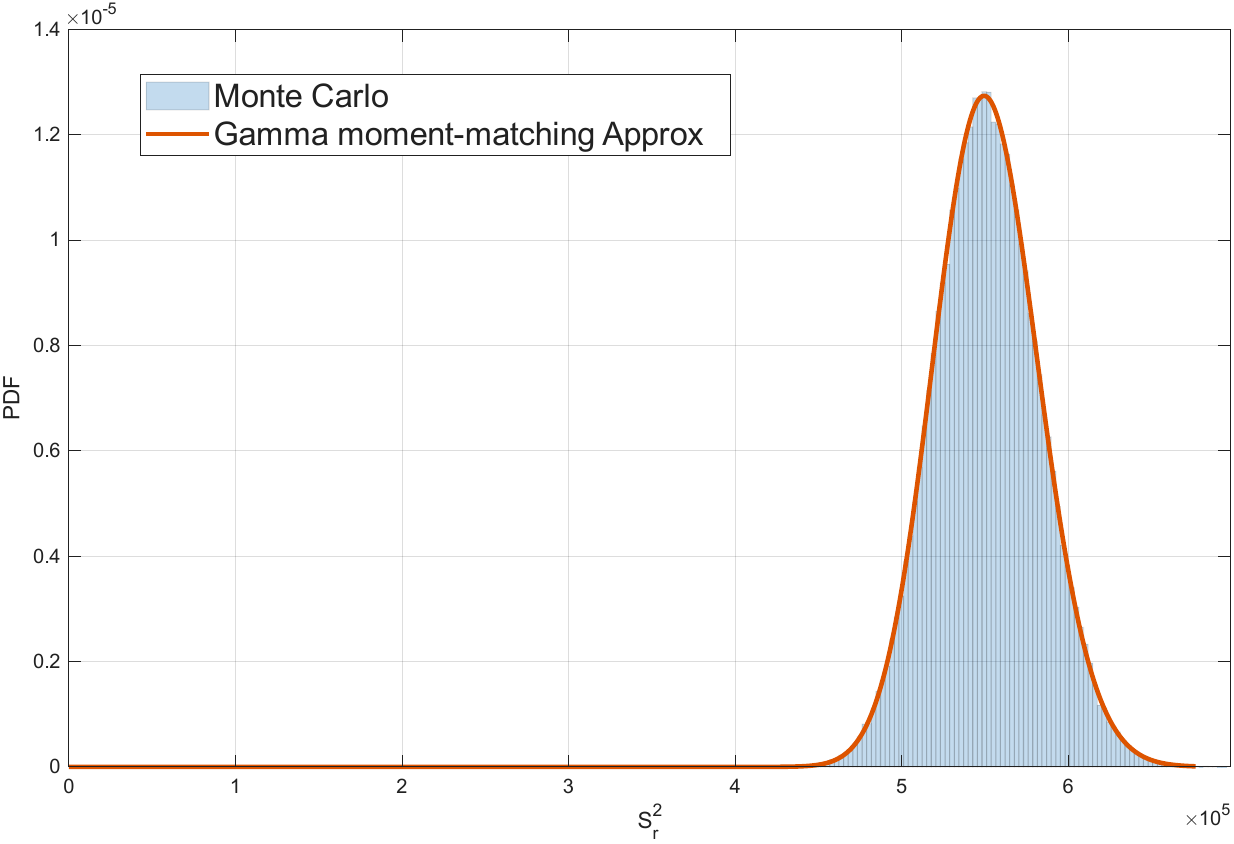}
  \caption{PDF Validation of RIS channel gain $S_r^2$ in (\ref{sr}) with $M_t=16$, $N=200$ and $K_c$=2.}
\vspace{-1.6em}
 \label{Sr2}
\end{center}
\end{figure}

\begin{figure}[!ht]
  \begin{center}
  \includegraphics[width=0.95\linewidth]{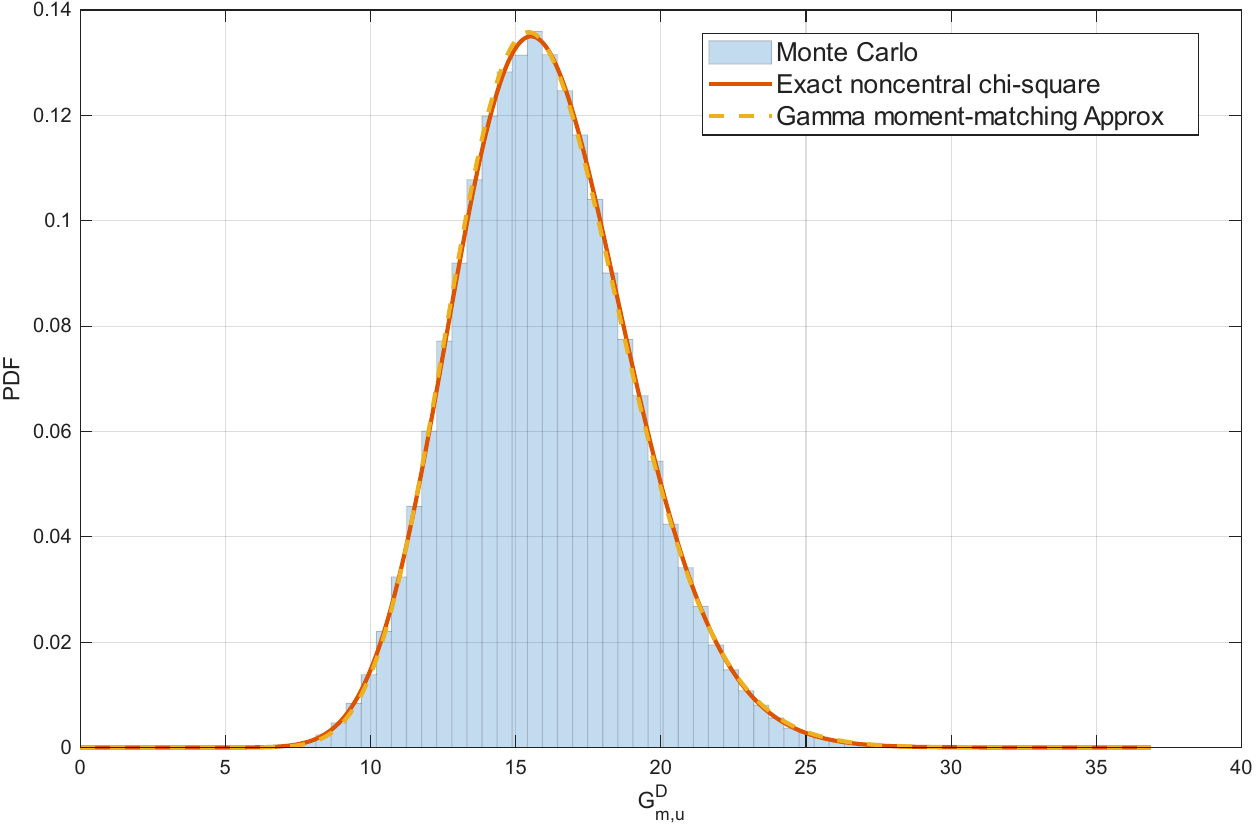}
\caption{PDF validation of  direct transmission channel gain $G_{m,u}^D$ in (\ref{sinrcD}) with $M_t=16$ and $K_c=2$.}
\vspace{-1.6em}
 \label{Gmu}
\end{center}
\end{figure}

In this section, we first validate the gamma moment match approaches utilized in RIS-assisted serving channel and direct transmission channel in Fig. \ref{Sr2} and \ref{Gmu}.

Then we use Monte-Carlo simulations to validate the derived  positioning CRLB and communication coverage expressions. The simulation parameters are listed in Table \ref{parameterssg}.

\begin{table}
\begin{center}
\caption{System parameters in the numerical computation}
\begin{tabular}{|m{6cm}|m{2cm}|}\hline
BS/RIS/UE distribution &  PPP/BPP/uniform   \\ \hline
Density of BSs($\lambda_m$) [$\mathrm{m}^{-2}$] & $10^{-5}$ \\ \hline
Number of RISs ($K$)  & Variable\\ \hline
Number of cooperative sensing BSs ($M$)  & Variable\\ \hline
blockage parameter ($\beta$) [$\mathrm{m^{-1}}$] & $4*10^-3$\\ \hline
The number of BS antennas ($M_t$/$M_r$)  & 16/4\\ \hline
Bandwidth allocation for sensing [MHz] & 10  \\ \hline
Sensing and Communication Power ($P_s$/$P_c$) [W] & 20/20 \\ \hline
Received power threshold  ($P_T$) [W]& Variable \\\hline
Sensing interference suppression radius ($X$)  [m]& Variable \\\hline
RISs deployment radius  ($\rho_0$, $R$) [m]&20, 50/150 \\\hline
Noise power ($\sigma^2$) [W ] & $10^{-9}$ \\\hline
LoS/NLoS/ pathloss exponent ($\alpha_L/\alpha_N$) & 2/4\\\hline
Number of reflecting elements per RIS ($N$) & 200 \\\hline
Communication threshold  ($T$) [dB ] & [-10:5:20]\\\hline
Rician factor ($K_c$) & 2\\\hline

Carrier frequency  [Hz] &  $5\times10^9$ \\\hline

\end{tabular}
\vspace{-2em}
\label{parameterssg}
\end{center}
\end{table}

\subsection{Sensing Performance}
\begin{figure}[!ht]
  \begin{center}
  \includegraphics[width=0.95\linewidth]{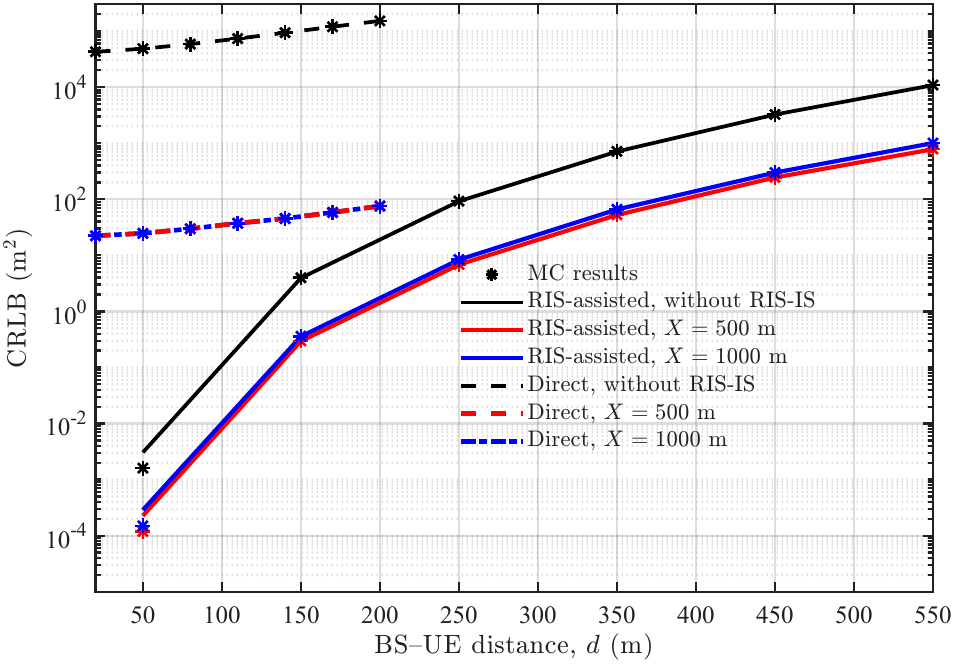}
  \caption{Comparison of CRLB w/wo sensing interference suppression of RIS/DT UEs  }
\vspace{-1.6em}
 \label{CRLBinterference}
\end{center}
\end{figure}

Fig. \ref{CRLBinterference} compares the CRLB with and without RIS-IS for RIS-assisted and DT UEs. For DT UEs, the CRLB is higher than $10^4$ without RIS-IS, but is reduced to below $10^2$ with RIS-IS. For RIS-assisted UEs, RIS-IS also provides a significant CRLB reduction. Moreover, the curves for $X=500$ m and $X=1000$ m almost overlap, since increasing $X$ beyond $500$ m suppresses only weak residual interference while introducing additional RIS gain loss.

\begin{figure}[!ht]
  \begin{center}
  \includegraphics[width=0.95\linewidth]{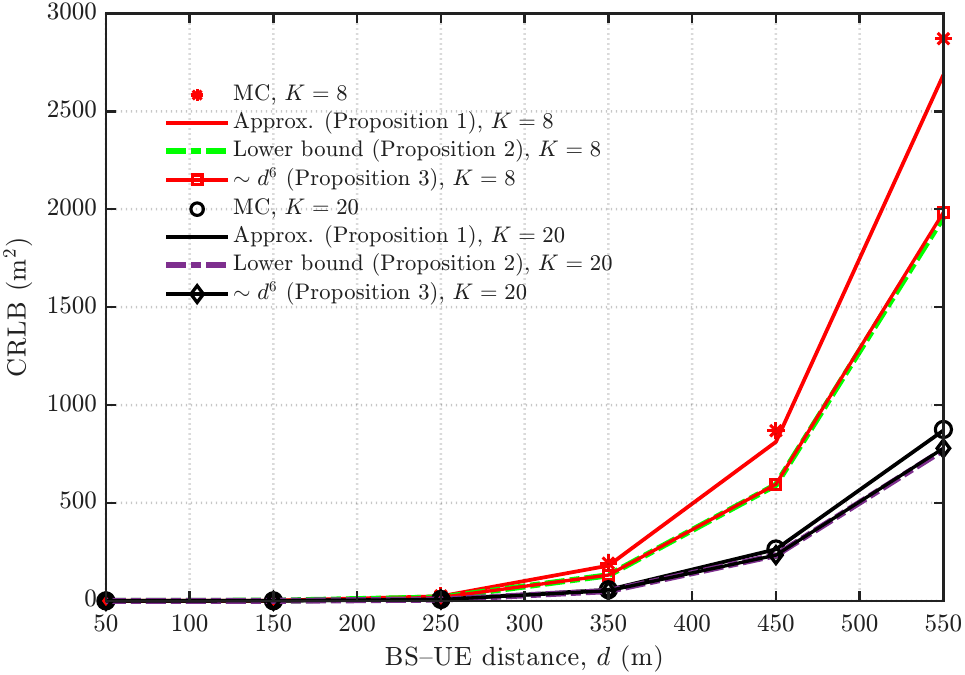}
  \caption{CRLB analysis of RIS assisted UEs}
\vspace{-1.6em}
 \label{CRLBRIS}
\end{center}
\end{figure}

Fig. \ref{CRLBRIS} shows the CRLB of RIS-assisted UEs in sets $U_1$ and $U_2$. The approximation in Proposition \ref{lemma:expected_crlb_ratio} matches the MC results well, especially for larger $K$. Increasing the number of RISs $K$ significantly reduces the CRLB due to enhanced geometric diversity and accumulated Fisher information. The lower bounds in Propositions \ref{propcrlbound} and \ref{prop:crlb_divergence_large_d} are also validated, showing that the CRLB scales as $d^6$ in the large-distance regime, which explains its rapid growth as $d$ increases.

\begin{figure}[!ht]
  \begin{center}
  \includegraphics[width=0.95\linewidth]{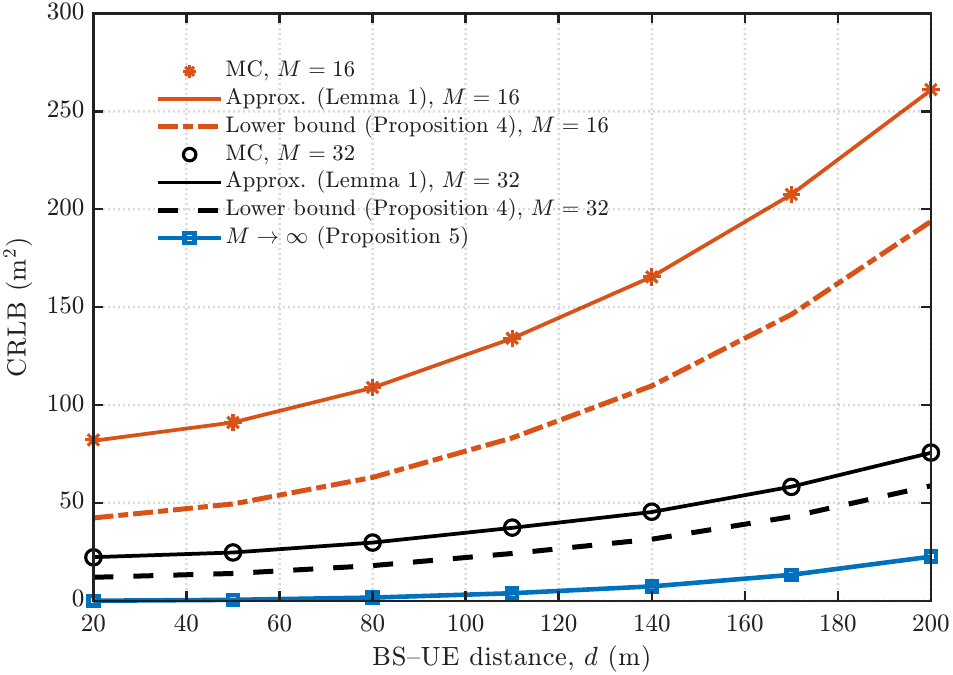}
  \caption{CRLB analysis of direct transmission UEs  }
\vspace{-1.6em}
 \label{CRLBDT}
\end{center}
\end{figure}

Fig. \ref{CRLBDT} evaluates the CRLB of DT UEs. The tractable expression in Lemma \ref{lemmaCRLBDT} closely matches the MC results. As the number of cooperative LoS BSs $M$ increases, the CRLB decreases significantly due to improved geometric diversity. The dashed curves represent the lower bound in Proposition \ref{propCRLBLB}, while the blue solid curve corresponds to the asymptotic CRLB in Proposition \ref{prop:direct_crlb_min_los}, where all LoS BSs participate in cooperative sensing, serving as the performance limit of BS cooperation.

\subsection{Communication Performance}
\begin{figure}[!t]
  \begin{center}
  \includegraphics[width=0.95\linewidth]{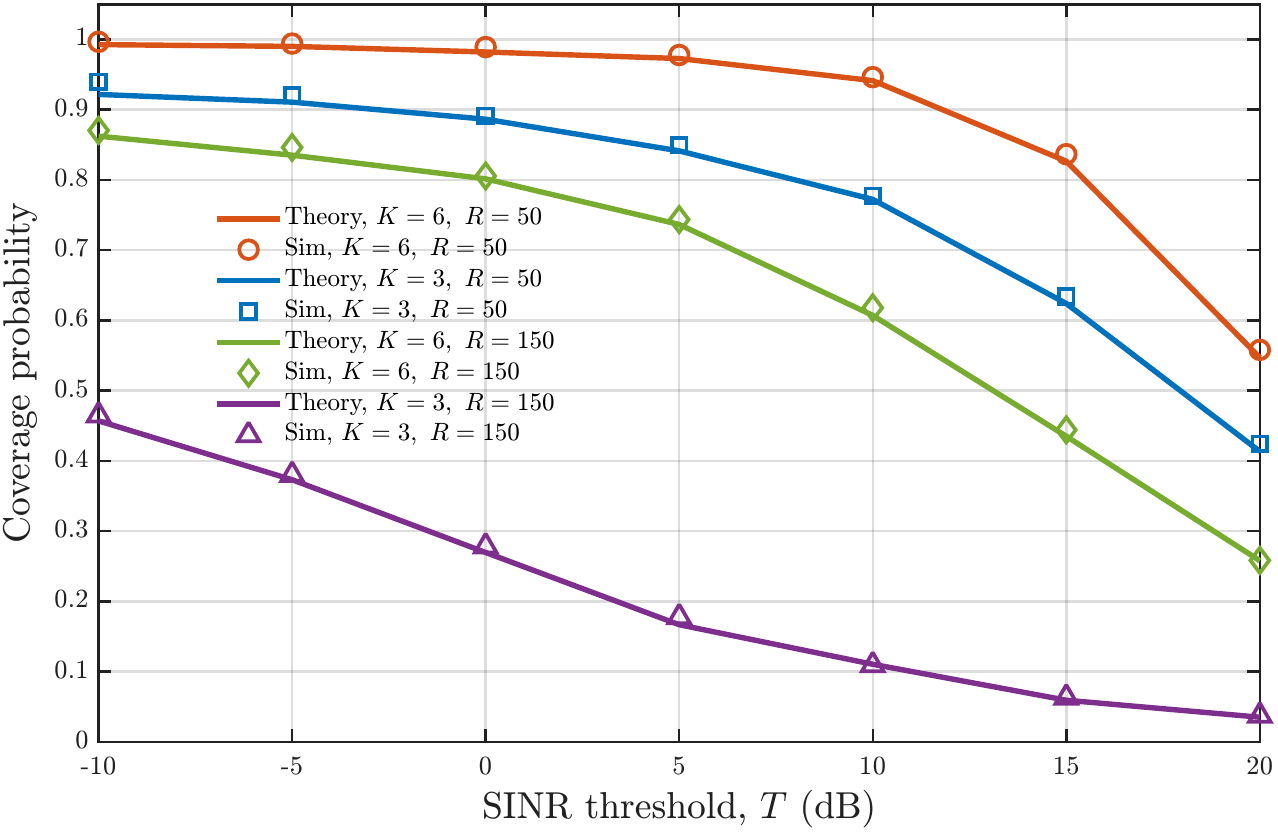}
  \caption{Communication coverage probability versus $T$ for UEs in set $U_1$.}
\vspace{-1.6em}
 \label{coverageu1}
\end{center}
\end{figure}

\begin{figure}[!ht]
  \begin{center}
  \includegraphics[width=0.95\linewidth]{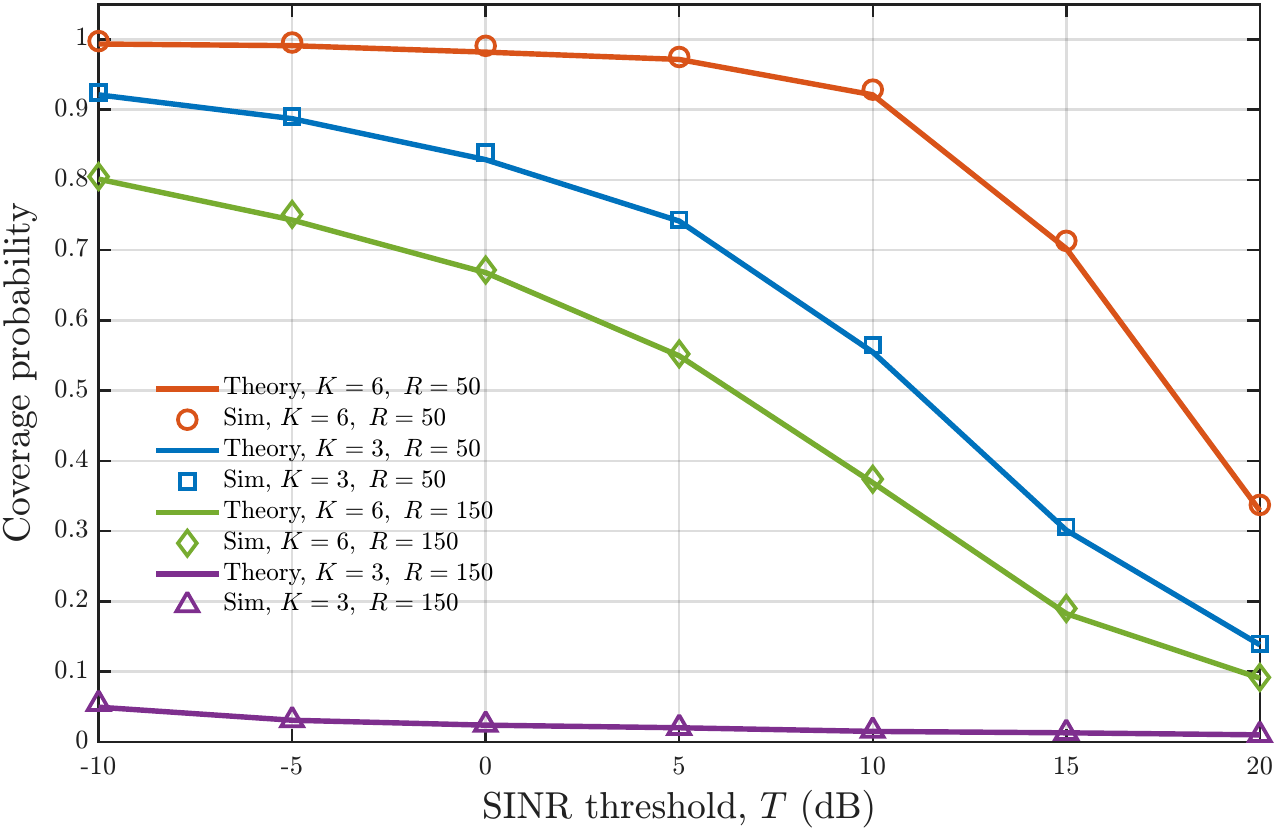}
  \caption{Communication coverage probability versus $T$ for UEs in set $U_2$.}
\vspace{-1.2em}
 \label{coverageU2}
\end{center}
\end{figure}
\begin{figure}[!ht]
  \begin{center}
  \includegraphics[width=0.95\linewidth]{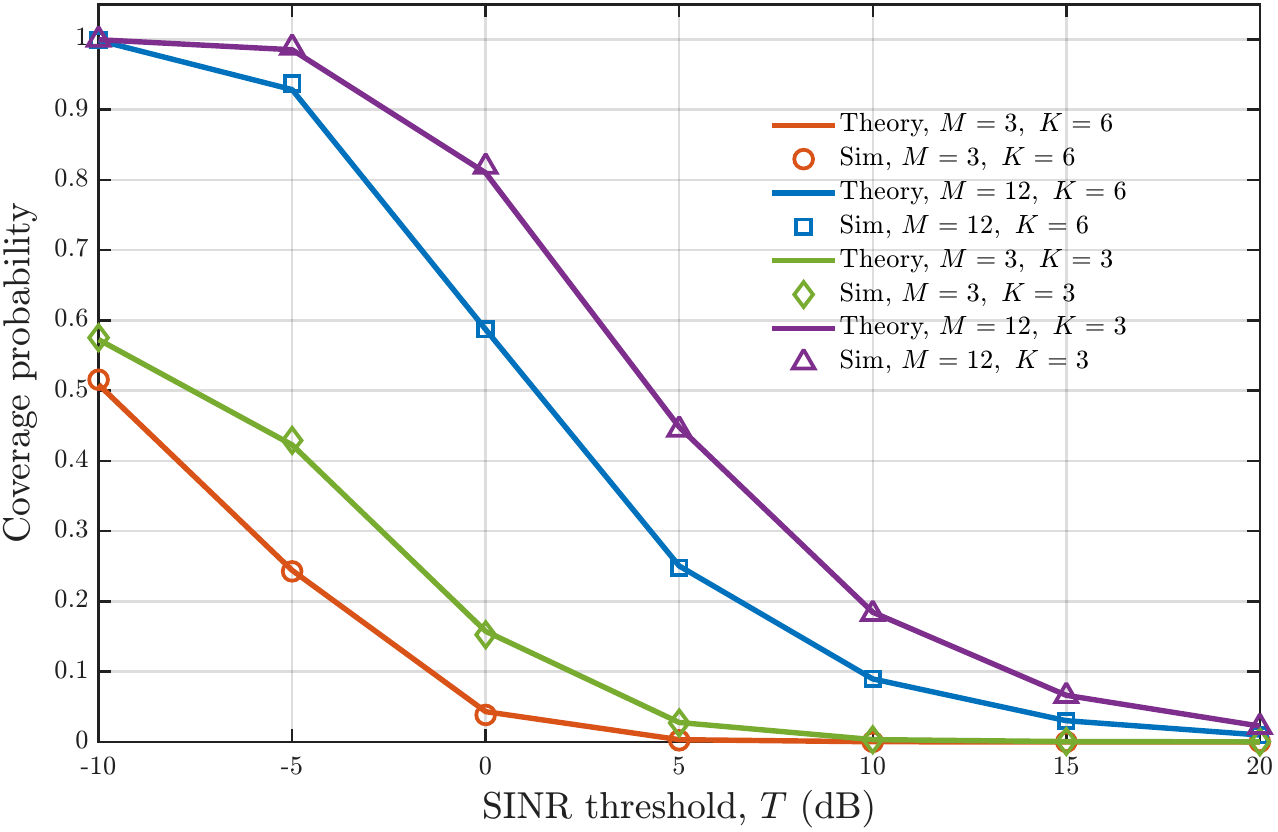}
  \caption{Communication coverage probability versus $T$ for UEs in set $U_3$.}
\vspace{-1.6em}
 \label{coverageU3}
\end{center}
\end{figure}

\begin{figure}[!htbp]
  \begin{center}
  \includegraphics[width=0.95\linewidth]{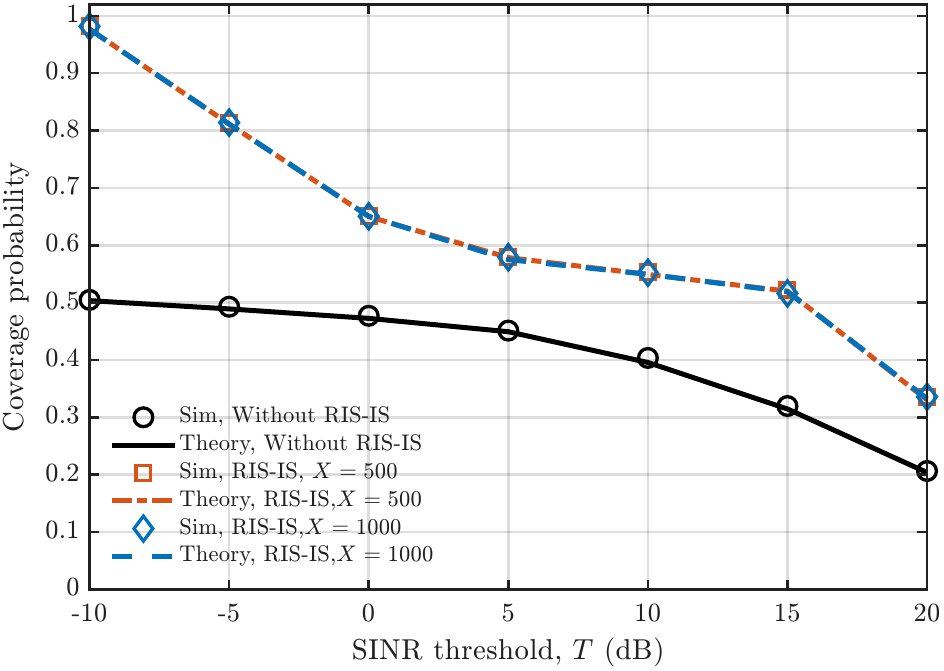}
  \caption{Network coverage probability versus  $T$ with and without RIS-IS. }
\vspace{-1.6em}
 \label{coveragex}
\end{center}
\end{figure}

\begin{figure}[!htbp]
  \begin{center}
  \includegraphics[width=0.95\linewidth]{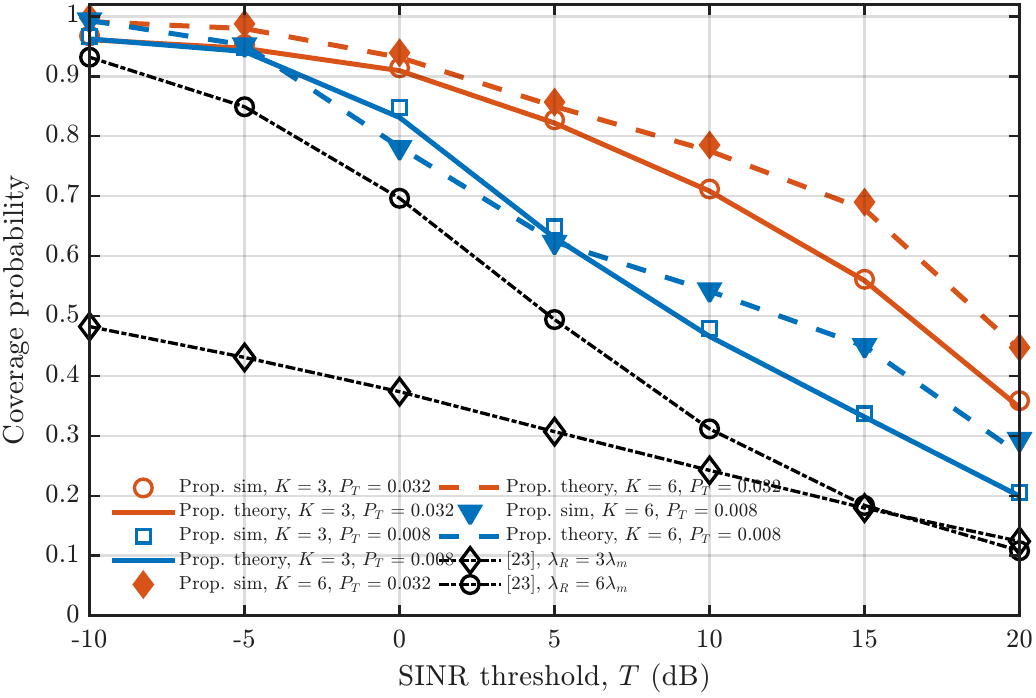}
  \caption{Network coverage probability versus $T$ under different $P_T$, compared with the baseline in~\cite{10938034}. }
\vspace{-1.6em}
 \label{coveragenetwork}
\end{center}
\end{figure}

Figs. \ref{coverageu1} and \ref{coverageU2} show the communication coverage probabilities of RIS-assisted UEs in sets $U_1$ and $U_2$, respectively. Increasing the number of assisting RISs improves coverage due to stronger non-coherent power combining. Deploying RISs closer to the serving BS also enhances coverage, as the reduced BS--RIS path loss enhances the cascaded BS--RIS--UE channel and   dominates the possible increase in the RIS--UE distance.

The comparison between the two figures shows that $U_1$ achieves higher coverage than $U_2$, particularly at large SINR thresholds. This is because UEs in $U_1$ are not constrained by the threshold distance and may still be close to the serving BS, whereas all UEs in $U_2$ satisfy $d>r_T$, resulting in weaker cascaded links and faster high-threshold coverage degradation.

Fig. \ref{coverageU3} shows the coverage probability of set $U_3$, i.e., LoS UEs directly served by the BS under $P_T \leq 0.008$ W. Increasing the number of cooperative BSs, $M$, significantly improves the coverage probability due to the reduced positioning CRLB. Conversely, increasing the number of RISs, $K$, degrades the coverage of DT users by introducing stronger reflected interference from RISs.

Fig.~\ref{coveragex} shows that the proposed RIS-IS scheme significantly
improves network coverage by suppressing RIS-mediated sensing interference
around the serving BS, achieving about a $29\%$ gain at $T=5$ dB despite the
RIS target-gain loss. This improvement stems from the coupling between
positioning and communication: reduced sensing interference improves
positioning accuracy, which in turn alleviates positioning-error-induced
communication degradation. The curves for $X=500$ m and $X=1000$ m almost
overlap because the dominant nearby interference has already been suppressed
when $X=500$ m, while further increasing $X$ mainly removes weak residual
interference and causes additional RIS target-gain loss.

Fig.~\ref{coveragenetwork} verifies the effectiveness of the proposed
association and cooperative RIS schemes. A larger threshold,
$P_T=0.032$ W, achieves higher coverage than $P_T=0.008$ W, since more
weak direct-link UEs are offloaded to RIS-assisted transmission.
The proposed
scheme also outperforms the nearest-RIS-based association model
in~\cite{10938034}, where RISs are modeled as an independent PPP and each UE
is served by a single selected RIS. For fairness, the same RIS-IS scheme is
applied to both schemes. In addition, the baseline uses one selected RIS with
$KN$ elements, while the proposed scheme uses $K$ cooperative RISs with $N$
elements each. At $T=5$ dB and $K=6$, the proposed scheme improves the
coverage probability over the baseline by approximately $26\%$ and $68\%$
for $P_T=0.008$ W and $P_T=0.032$ W, respectively. This gain is mainly due
to more effective UE association, non-coherent RIS power combining, and
reduced positioning-error-induced beam-misalignment loss.

\section{Conclusion}
\label{sec:conclusion}
In this paper, we have developed a theoretical framework for multi-RIS-assisted ISAC networks with coordinated reflection. We have proposed an  RIS-IS strategy to mitigate RIS-induced sensing interference and interference from non-target objects, and derived tractable positioning CRLB expressions for both RIS-assisted and  DT UEs. By incorporating blockage-induced LoS/NLoS states and a received-power threshold, we have obtained the association probabilities and serving-distance distributions, and characterized the communication coverage probability under positioning-induced beam misalignment. Numerical results showed that RIS-IS improves the coverage probability by approximately $29\%$ at an SINR threshold of $5$ dB, while the proposed multi-RIS cooperative transmission model achieves an additional $26\%$ gain over the conventional nearest-RIS association model. These results highlight the benefits of joint RIS coordination, sensing interference suppression, and sensing-aware communication design in future ISAC networks.

\section{Appendix}
\subsection{Proof of Proposition 1}
\label{proofp1}

For the two-dimensional FIM, using $u_{x,k}^2+u_{y,k}^2=1$, we have
\begin{equation}
\label{FxxFyy}
F_{xx}+F_{yy}=\sum_{k=1}^{K}\omega_k .
\end{equation}
Moreover, the determinant of a sum of rank-one matrices satisfies
\begin{equation}
\label{Fxy}
F_{xx}F_{yy}-F_{xy}^2
=
\sum_{1\le i<j\le K}
\omega_i\omega_j
\sin^2(\varphi_i-\varphi_j).
\end{equation}
Substituting \eqref{FxxFyy} and \eqref{Fxy} into
$\operatorname{tr}(\mathbf F_A^{-1})=(F_{xx}+F_{yy})/(F_{xx}F_{yy}-F_{xy}^2)$
gives \eqref{CRLBN}.

When $K$ is sufficiently large, the denominator in \eqref{CRLBN}
is concentrated around its mean, and we use
$\mathbb E[X/Y]\approx \mathbb E[X]/\mathbb E[Y]$, where
\begin{equation}
X=\sum_{k=1}^{K}\omega_k,\quad
Y=
\sum_{1\le i<j\le K}
\omega_i\omega_j\sin^2(\varphi_i-\varphi_j).
\end{equation}
Due to the uniform RIS angular distribution and the symmetry with
respect to the BS--target axis,
\begin{equation}
\mathbb E_{\theta}\!\left[
\omega_k(\theta)u_{x,k}(\theta)u_{y,k}(\theta)
\right]=0,
\end{equation}
which gives $\mathbb E[\omega_k]=A_{x,k}+A_{y,k}$. For two independent
RIS links $i$ and $j$,
\begin{equation}
\mathbb E\!\left[
\omega_i\omega_j\sin^2(\varphi_i-\varphi_j)
\right]
=
A_{x,i}A_{y,j}+A_{y,i}A_{x,j}.
\end{equation}
Substituting these identities into the ratio approximation yields
\eqref{eq:expected_crlb_ratio}.

Finally, since the RISs are uniformly distributed in the annulus,
$T=(\rho^2-\rho_0^2)/(R^2-\rho_0^2)\sim \mathrm U[0,1]$. Hence, the
$k$-th ordered variable satisfies
$T_{(k)}\sim\mathrm{Beta}(k,K-k+1)$, which leads to
\eqref{eq:mean_ordered_rho}. The approximation follows by replacing
$T_{(k)}$ with its mean $k/(K+1)$.

\subsection{Proof of Proposition 2}
\label{proofp2}
Under the mean-distance approximation given in (\ref{eq:mean_ordered_rho}), the randomness of \(\mathbf{F}_k\) comes from the RIS angle \(\theta_k\). Thus,
\begin{equation}
\mathbb{E}\left[\mathbf{F}_A\right]
=
\sum_{k=1}^{K}
\mathbb{E}_{\theta_k}\left[\mathbf{F}_k\right].
\end{equation}
Since the RIS angles are independently and uniformly distributed over \([0,2\pi)\), and the geometry is symmetric with respect to the BS--target axis, the cross term satisfies
\begin{equation}
\mathbb{E}_{\theta_k}
\left[
\omega_k(\theta_k)u_{x,k}(\theta_k)u_{y,k}(\theta_k)
\right]
=0 .
\end{equation}
Therefore,
\begin{equation}
\mathbb{E}_{\theta_k}\left[\mathbf{F}_k\right]
=
\left[
\begin{array}{cc}
A_{x,k} & 0\\
0 & A_{y,k}
\end{array}
\right],
\end{equation}
which gives
\begin{equation}
\mathbb{E}\left[\mathbf{F}_A\right]
=
\left[
\begin{array}{cc}
\sum_{k=1}^{K}A_{x,k} & 0\\
0 & \sum_{k=1}^{K}A_{y,k}
\end{array}
\right].
\end{equation}
Taking the inverse and then the trace yields
\begin{equation}
\underline{\mathrm{CRLB}}^{R}
=
\frac{1}{\sum_{k=1}^{K}A_{x,k}}
+
\frac{1}{\sum_{k=1}^{K}A_{y,k}} .
\end{equation}

Finally, since the matrix inverse is operator convex over the cone of positive definite matrices, we have

\begin{equation}
\mathbb{E}\left[
\operatorname{tr}\left(\mathbf{F}_A^{-1}\right)
\right]
\geq
\operatorname{tr}
\left(
\left(
\mathbb{E}\left[\mathbf{F}_A\right]
\right)^{-1}
\right),
\end{equation}
which completes the proof.

\subsection{Proof of Proposition 3}
\label{proofp3}
Let
\begin{equation}
a_k=\frac{\bar{\rho}_k}{R},\qquad a_k\in\left[\frac{\rho_0}{R},1\right],
\end{equation}
Given that \(d=xR\) and \(\bar{\rho}_k=a_kR\). Since \(a_k\) is bounded and independent of \(x\), as \(x\to\infty\), we have
\begin{equation}
\left|d^2-\bar{\rho}_k^2\right|^3
=
R^6\left|x^2-a_k^2\right|^3
\sim R^6x^6 .
\end{equation}
Therefore, for $\alpha_L=2$,
\begin{align}
A_{x,k}
&=
\frac{\zeta_N\bar{\rho}_k^{-4}}{2}
\frac{2d^2+\bar{\rho}_k^2}
{\left|d^2-\bar{\rho}_k^2\right|^3} \nonumber\\
&=
\frac{\zeta_N}{2R^8}
a_k^{-4}
\frac{2x^2+a_k^2}
{\left|x^2-a_k^2\right|^3}
\sim
\frac{\zeta_N}{R^8}a_k^{-4}x^{-4},
\end{align}
and
\begin{align}
A_{y,k}
&=
\frac{\zeta_N\bar{\rho}_k^{-4}}{2}
\frac{\bar{\rho}_k^2}
{\left|d^2-\bar{\rho}_k^2\right|^3} \nonumber\\
&=
\frac{\zeta_N}{2R^8}
a_k^{-2}
\frac{1}
{\left|x^2-a_k^2\right|^3}
\sim
\frac{\zeta_N}{2R^8}a_k^{-2}x^{-6}.
\end{align}
Hence,
\begin{equation}
\sum_{k=1}^{K}A_{x,k}
\sim
\frac{\zeta_N}{R^8}x^{-4}
\sum_{k=1}^{K}a_k^{-4},
\end{equation}
and
\begin{equation}
\sum_{k=1}^{K}A_{y,k}
\sim
\frac{\zeta_N}{2R^8}x^{-6}
\sum_{k=1}^{K}a_k^{-2}.
\end{equation}
Using
\begin{equation}
\underline{\mathrm{CRLB}}^{R}
=
\frac{1}{\sum_{k=1}^{K}A_{x,k}}
+
\frac{1}{\sum_{k=1}^{K}A_{y,k}},
\end{equation}
we obtain
\begin{align}
\underline{\mathrm{CRLB}}^{R}
&\sim
\frac{R^8}{\zeta_N\sum_{k=1}^{K}a_k^{-4}}x^4
+
\frac{2R^8}{\zeta_N\sum_{k=1}^{K}a_k^{-2}}x^6 .
\end{align}
Since the second term dominates as \(x\to\infty\), it follows that
\begin{equation}
\underline{\mathrm{CRLB}}^{R}
\sim
\frac{2R^8}{\zeta_N\sum_{k=1}^{K}a_k^{-2}}x^6
=\frac{2}{\zeta_N\sum_{k=1}^{K}\bar{\rho}_k^{-2}}d^6.
\end{equation}
Because
$\frac{2}{\zeta_N\sum_{k=1}^{K}\bar{\rho}_k^{-2}}>0$,
we have
\begin{equation}
\lim_{d\to\infty}\underline{\mathrm{CRLB}}^{R}=\infty .
\end{equation}
This completes the proof.

\subsection{Proof of Lemma 1}
\label{proofl1}
Define the complex random phasor
\begin{align}
Z
=
\sum_{m=1}^{M}
\omega_m e^{j2\theta_m}.
\end{align}
Then
\begin{align}
F_{xx}F_{yy}-F_{xy}^2
=
\frac{S^2-|Z|^2}{4}.
\end{align}
Since
$
F_{xx}+F_{yy}=S,
$
we have
\begin{align}
\operatorname{tr}\left(\mathbf F_A^{-1}\right)
=
\frac{F_{xx}+F_{yy}}
{F_{xx}F_{yy}-F_{xy}^2}
=
\frac{4S}{S^2-|Z|^2}.
\end{align}
By writing
$
Z=S\sum_{m=1}^{M}q_m e^{j2\theta_m}
$
and defining
$
U=\left|\sum_{m=1}^{M}q_m e^{j2\theta_m}\right|,
$
we obtain
\begin{align}
\operatorname{tr}\left(\mathbf F_A^{-1}\right)
=
\frac{4}{S}
\frac{1}{1-U^2}.
\end{align}
Taking expectation over the angular directions gives
\begin{align}
\mathrm{CRLB}^D_{\theta}
=
\frac{4}{S}
\mathbb E_U
\left[
\frac{1}{1-U^2}
\right]
=
\frac{4}{S}
\int_{0}^{1}
\frac{f_U(u)}{1-u^2}
\,du.
\end{align}

It remains to characterize $f_U(u)$. Since
$
\sum_{m=1}^{M}q_m e^{j2\theta_m}
$
is the endpoint of a two-dimensional random walk with step lengths $\{q_m\}_{m=1}^{M}$ and uniformly distributed directions, its two-dimensional characteristic function is:
$\Phi(t)
=
\prod_{m=1}^{M}
J_0(q_m t)$.

The corresponding radial density is obtained through the inverse Hankel transform as
\begin{align}
f_U(u)
=
u
\int_{0}^{\infty}
J_0(ut)
\prod_{m=1}^{M}
J_0(q_m t)
\,t\,dt.
\end{align}
Substituting this expression into the angular expectation completes the proof.

\subsection{Proof of Proposition 4}
\label{proofp4}

$\mathbb{E}\left[\operatorname{tr}\left(\mathbf{F}_A^{-1}\right)\right]$ in (\ref{CRLBD}) can be derived similar as (\ref{FxxFyy}) and (\ref{Fxy}). Then based on Jensen inequality,
\begin{align}
\mathbb{E}_\theta\left[\operatorname{tr}\left(\mathbf{F}_A^{-1}\right)\right]&=\mathbb{E}_\theta\left[\frac{
\sum_{m=1}^{M}\omega_m
}{
\sum_{1\le i<j\le M}
\omega_i\omega_j
\sin^2(\theta_i-\theta_j)
}\right]  \nonumber \\
&\geq \frac{
\sum_{m=1}^{M}\omega_m
}{
\mathbb{E}_\theta\left[\sum_{1\le i<j\le M}
\omega_i\omega_j
\sin^2(\theta_i-\theta_j)\right]
}.
\end{align}

For isotropically distributed BS directions, the angular difference satisfies
\begin{equation}
\mathbb E
\left[
\sin^2(\theta_i-\theta_j)
\right]
=
\frac{1}{2}.
\end{equation}
Using this pairwise-angle approximation yields
\begin{equation}
\mathbb{E}\left[\operatorname{tr}
\left(
\mathbf F_A^{-1}
\right)\right]
\geq
\frac{
2\sum_{m=1}^{M}\omega_m
}{
\sum_{1\le i<j\le M}
\omega_i\omega_j
}.
\end{equation}
where $\omega_m$ is expressed from (\ref{omegam}) to (\ref{Erm}).

\subsection{Proof of Proposition 5}
\label{proofp5}

Let $a_0=d^{-2\alpha_{\mathrm L}}$ denote the distance-weighted contribution of the serving BS. Since the serving BS is located on the BS--UE axis, its FIM contribution is
\begin{equation}
\mathbf F_0
=
\zeta_L a_0
\begin{bmatrix}
1&0\\
0&0
\end{bmatrix}.
\end{equation}
For the remaining LoS BSs outside distance $d$, Campbell's theorem gives the mean aggregate distance-weighted contribution as
\begin{align}
&A_d
=
\mathbb E
\left[
\sum_{x\in\Phi_{\mathrm L}\cap\{r>d\}}
\|x\|^{-2\alpha_{\mathrm L}}
\right] \nonumber\\
&=
2\pi\lambda_m
\int_d^\infty
r^{1-2\alpha_{\mathrm L}}e^{-\beta r}\,\mathrm dr
=
2\pi\lambda_m
\beta^{2\alpha_{\mathrm L}-2}
\Gamma\left(2-2\alpha_{\mathrm L},\beta d\right).
\end{align}
Since the angular directions of the LoS BSs are uniformly distributed,
$\mathbb E[\cos^2\theta]=\mathbb E[\sin^2\theta]=1/2$ and
$\mathbb E[\sin\theta\cos\theta]=0$. Hence, the mean FIM from all
cooperative LoS BSs is
\begin{equation}
\mathbb E[\mathbf F_{\mathrm{coop}}]
=
\frac{\zeta_LA_d}{2}\mathbf I_2 .
\end{equation}
Therefore, in the all-LoS-BS cooperation limit,
\begin{equation}
\mathbb E[\mathbf F_A]
=
\zeta_L
\begin{bmatrix}
a_0+\frac{A_d}{2} & 0\\
0 & \frac{A_d}{2}
\end{bmatrix}.
\end{equation}
Taking the trace of its inverse yields
\begin{align}
\lim_{M\to\infty}\underline{\mathrm{CRLB}}^D
&=
\operatorname{tr}\left(
\mathbb E[\mathbf F_A]^{-1}
\right) \nonumber\\
&=
\frac{
2\left(d^{-2\alpha_{\mathrm L}}+A_d\right)
}{
\zeta_L
\left(
d^{-2\alpha_{\mathrm L}}A_d+\frac{A_d^2}{2}
\right)
}.
\end{align}
This completes the proof.

\subsection{Proof of Lemma 2}
\label{proofl2}
Let $D$ denote the distance from the typical UE to its nearest BS. Since the BSs follow a homogeneous PPP with density $\lambda_m$, the PDF of $D$ is
\begin{equation}
f_D(d)=2\pi\lambda_m d e^{-\pi\lambda_m d^2},\qquad d>0 .
\end{equation}
Given $D=d$, the LoS probability is $e^{-\beta d}$, while the NLoS probability is $1-e^{-\beta d}$. Under the proposed association policy, the UE belongs to $\mathcal U_1$ if the nearest BS--UE link is NLoS, belongs to $\mathcal U_2$ if the link is LoS and $d>r_T$, and belongs to $\mathcal U_3$ if the link is LoS and $0<d<r_T$. Therefore,

\begin{equation}
\begin{aligned}
P_1
&=\int_0^\infty f_D(d)\left(1-e^{-\beta d}\right)\,\mathrm d d,\\
P_2
&=\int_{r_T}^\infty f_D(d)e^{-\beta d}\,\mathrm d d,\quad
P_3
=\int_0^{r_T} f_D(d)e^{-\beta d}\,\mathrm d d .
\end{aligned}
\end{equation}

Let $a=\pi\lambda_m$. The required integrals can be evaluated using
\begin{align}
&\int_x^\infty 2ad e^{-ad^2-\beta d}\mathrm d d
= \nonumber \\
&e^{-ax^2-\beta x}
-
\frac{\beta\sqrt{\pi}}{2\sqrt a}
\exp\left(\frac{\beta^2}{4a}\right)
\operatorname{erfc}
\left(
\sqrt a x+\frac{\beta}{2\sqrt a}
\right).
\end{align}
Setting $x=0$ gives the closed-form expression of $P_1$, setting $x=r_T$ gives $P_2$, and subtracting the integral over $[r_T,\infty)$ from that over $[0,\infty)$ gives $P_3$.

Finally, the conditional serving-distance PDFs follow directly from Bayes' rule:
\begin{equation}
f_{D|\mathcal U_i}(d)
=
\frac{f_D(d)\mathbb P(\mathcal U_i|D=d)}{P_i},
\end{equation}
with the corresponding supports $d>0$, $d>r_T$, and $0<d<r_T$ for $\mathcal U_1$, $\mathcal U_2$, and $\mathcal U_3$, respectively. This completes the proof.

\subsection{Proof of Proposition 6}
\label{proofp6}

For a given serving distance $d$, define
$Z=S_R-T(I+\sigma_n^2)$. By the Gil--Pelaez inversion theorem,
\begin{equation}
P_{\mathrm{cov}}^R(T|d)
=
\frac12+
\frac1\pi
\int_0^\infty
\frac{\operatorname{Im}\{\phi_Z(\omega|d)\}}{\omega}
\,\mathrm d\omega .
\end{equation}
Since $S_R$ and $I$ are independent conditioned on $d$,
\begin{equation}
\phi_Z(\omega|d)
=
\mathcal L_{S_R}(-\mathrm i\omega|d)
\mathcal L_I(\mathrm i\omega T|d)
e^{-\mathrm i\omega T\sigma_c^2}.
\end{equation}
Averaging $P_{\mathrm{cov}}^R(T|d)$ over the serving-distance
distribution gives the stated coverage probability.

Given  $d$, the desired power from the $k$-th RIS is
\begin{equation}
S_k
=
P_c\eta^R(d)G_k
\left(\rho_kR_k(\phi)\right)^{-2},
\end{equation}
where $G_k\sim\Gamma(\kappa_r,\omega_r)$ and
$R_k^2(\phi)=d^2+\rho_k^2-2d\rho_k\cos\phi$. Let $u=\rho_k^2$. Then
\begin{equation}
\mathbb E[e^{-sS_k}|u,\phi]
=
\left(
1+
\frac{sP_c\eta^R(d)\omega_r}
{u(d^2+u-2d\sqrt u\cos\phi)}
\right)^{-\kappa_r}.
\end{equation}
Averaging over $\phi\sim\mathrm U[0,2\pi)$ gives
\begin{equation}
\mathcal J(u;s,d)
=
\frac1{2\pi}
\int_0^{2\pi}
\left(
1+
\frac{sP_c\eta^R(d)\omega_r}
{u(d^2+u-2d\sqrt u\cos\phi)}
\right)^{-\kappa_r}
\,\mathrm d\phi .
\end{equation}
Since the $K$ RIS links are independently distributed,
\begin{equation}
\mathcal L_{S_R}(s|d)
=
\left[
\frac{1}{R^2-\rho_0^2}
\int_{\rho_0^2}^{R^2}
\mathcal J(u;s,d)\,\mathrm du
\right]^K .
\end{equation}

For the aggregate interference, applying the PGFL of the PPP outside the
exclusion radius $d$ yields
\begin{equation}
\mathcal L_I(s|d)
=
\exp\left(
-2\pi\lambda_m
\int_d^\infty
\left[
1-A_M(x,s)A_R^K(x,s)
\right]x\,\mathrm dx
\right).
\end{equation}
Since $h\sim\mathrm{Exp}(1)$, the direct inter-cell interference factor is
\begin{equation}
A_M(x,s)
=
\frac{e^{-\beta x}}{1+sP_cx^{-\alpha_L}}
+
\frac{1-e^{-\beta x}}{1+sP_cx^{-\alpha_N}},
\end{equation}
For RIS-reflected interference, using the cluster-center approximation
and $\alpha_L=2$, we have, for $i\in\{L,N\}$,
\begin{equation}
\mathbb E_G
\left[
e^{-sP_cG_R\rho^{-2}x^{-\alpha_i}}
\right]
=
\frac{1}{1+sP_ch_R\rho^{-2}x^{-\alpha_i}},
\end{equation}
where  $h_R=M_tN$ is the deterministic RIS-reflected
interference gain. Let $C_i=sP_ch_Rx^{-\alpha_i}$. Since
$u=\rho^2$ is uniformly distributed over $[\rho_0^2,R^2]$,
\begin{align}
H(C_i)
&=
\frac{1}{R^2-\rho_0^2}
\int_{\rho_0^2}^{R^2}
\frac{1}{1+C_i/u}\,\mathrm du \nonumber\\
&=
\frac{
R^2-\rho_0^2
-
C_i\ln\left(\frac{R^2+C_i}{\rho_0^2+C_i}\right)
}{
R^2-\rho_0^2
}.
\end{align}
Averaging over the LoS/NLoS state gives
\begin{equation}
A_R(x,s)
=
e^{-\beta x}H(C_L)
+
(1-e^{-\beta x})H(C_N),
\end{equation}
where $C_L=sP_cG_Rx^{-\alpha_L}$ and
$C_N=sP_cG_Rx^{-\alpha_N}$. This completes the proof.

\subsection{Proof of Proposition 7}
\label{proofp7}
Following DT channel defined in (\ref{sinrcD}), $G^D\sim \Gamma(\kappa_D,\omega_D)$, the conditional coverage probability of DT UEs can be written as
\begin{align}
P_{\mathrm{cov}}(T|d)
&=
\mathbb{P}
\left(
G>
\frac{T d^{\alpha_L}(I+\sigma_c^2)}
{P_c\eta(d)}
\,\middle|\, d
\right) \nonumber \\
&=
\mathbb{E}_{I|d}
\left[
Q\left(
\kappa_D,
\frac{T d^{\alpha_L}(I+\sigma_c^2)}
{P_c\eta^D(d)\omega_D}
\right)
\right],
\end{align}
where $Q(\cdot,\cdot)$ is the regularized upper incomplete Gamma function. Using Alzer's approximation,
\begin{equation}
Q(\kappa_r,z)
\approx
\sum_{n=1}^{\hat{k}}
(-1)^{n+1}
\binom{\hat{k}}{n}
\exp(-a n z),
\end{equation}
where $\hat{k}=\lceil \kappa_D\rceil$. With $a=\Gamma(\hat{k}+1)^{-1/\hat{k}}$, we have
\begin{align}
&P_{\mathrm{cov}}(T|d)= \sum_{n=1}^{\hat{k}}
(-1)^{n+1}
\binom{\hat{k}}{n}
\exp\left(
-a ns_d\sigma_c^2
\right)
\mathcal{L}_I
\left(
a n
s_d
\,\middle|\, d
\right),
\end{align}
where $s_d=\frac{T d^{\alpha_L}}
{P_c\eta^D(d)\omega_D}$. $\mathcal{L}_I(s|d)$ can  be  expressed similarly as (\ref{LIsd}).

\bibliographystyle{IEEEtran}
\bibliography{references}
\end{document}